\documentclass[11pt]{article}
\usepackage[T1]{fontenc}
\usepackage{lmodern}
\usepackage[margin=1in]{geometry}
\usepackage{amsmath}
\usepackage{booktabs}
\usepackage{array}
\usepackage{graphicx}
\usepackage{caption}
\usepackage{setspace}
\usepackage[authoryear,round]{natbib}
\PassOptionsToPackage{hyphens}{url}
\usepackage[hidelinks]{hyperref}

\newcommand{\tablenotes}[1]{\par\vspace{0.8ex}\begin{minipage}{0.97\textwidth}\footnotesize\setstretch{1}\textit{Notes.} #1\end{minipage}}
\newcommand{\fignotes}[1]{\par\vspace{0.4ex}\begin{minipage}{0.97\textwidth}\footnotesize\setstretch{1}\textit{Notes.} #1\end{minipage}}
\hypersetup{pdftitle={Can GDP Reporting Calendars Make Economic Shocks Appear Delayed? Evidence from Tropical Cyclones and Weather Shocks},pdfauthor={William Guey, Ziyi Qiao, Vitor de Moura, Daniel Jose, Rashik Jahangir and Jos\'e Orlando Gomes},pdfsubject={GDP reporting periods and the timing of estimated growth responses to weather shocks},pdfkeywords={GDP growth, weather shocks, tropical cyclones, fiscal years, national accounts, distributed lags}}
\title{Can GDP Reporting Calendars Make\\Economic Shocks Appear Delayed?\\[0.35em]{\large Evidence from Tropical Cyclones and Weather Shocks}}
\author{\parbox{\dimexpr\textwidth-2\tabcolsep\relax}{\centering
\normalsize William Guey\textsuperscript{1}, Ziyi Qiao\textsuperscript{2}, Vitor de Moura\textsuperscript{3},\\[2pt]Daniel Jose\textsuperscript{1}, Rashik Jahangir\textsuperscript{4} and Jos\'e Orlando Gomes\textsuperscript{5}\\[7pt]
\footnotesize \textsuperscript{1}\,Department of Industrial Engineering, Tsinghua University, Beijing, China\\
\textsuperscript{2}\,School of Economics and Management, Tsinghua University, Beijing, China\\
\textsuperscript{3}\,School of Social Sciences, Tsinghua University, Beijing, China\\
\textsuperscript{4}\,School of Environment, Tsinghua University, Beijing, China\\
\textsuperscript{5}\,Department of Industrial Engineering, Federal University of Rio de Janeiro, Rio de Janeiro, Brazil
}}
\date{}

\begin{document}
\begingroup\singlespacing\maketitle\endgroup\vspace{-2.5em}

\begin{abstract}
\noindent Matching storms to annual GDP by calendar year can make an immediate fall in output appear a year late. We document the months covered by annual GDP and use storm histories to measure this timing error. In quarterly data for 24 economies, we impose a loss lasting one quarter. For years ending in June, we estimate a loss of 0.98 log points in the storm's reporting year at full exposure to hurricane-force winds. Calendar matching assigns 0.04 log points to the storm year and 0.93 to the next. For years ending in March, the estimates nearly coincide. In observed data for 92 economies over 1980--2019, calendar matching changes the estimated growth response to tropical cyclones at full exposure by 0.01 log points in the storm year, $-0.20$ the next year and $-0.32$ over four years. All three differences are consistent with zero. For economies that report by fiscal year, the estimates depend heavily on Puerto Rico. We extend the comparison to five daily weather indices and provide the reporting calendar and code.
\end{abstract}

\begingroup\footnotesize\noindent\textbf{Keywords}\quad weather shocks, GDP growth, tropical cyclones, fiscal years, national accounts, distributed lags.

\par\endgroup

\section{Introduction}

\begin{figure}[tbp]
\centering
\includegraphics[width=\textwidth]{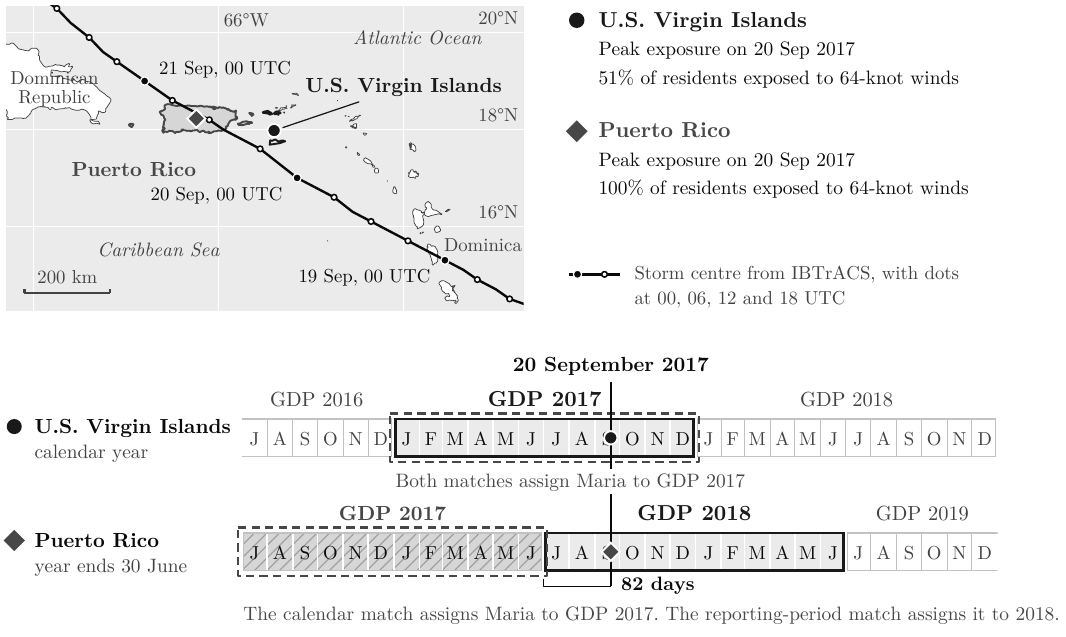}
\caption{Hurricane Maria and the GDP year in two neighbouring economies}
\label{fig:maria}
\fignotes{The solid outline marks the reporting period containing the local peak in exposure. The dashed outline marks the GDP year selected by calendar matching. Puerto Rico's year labelled 2017 ended 82 days before the peak. Percentages are modelled shares of residents exposed to winds of at least 64 knots. The track is from IBTrACS and the coastlines from Natural Earth.}
\end{figure}

Hurricane Maria crossed Puerto Rico on 20 September 2017. Puerto Rico's GDP year labelled 2017 had ended 82 days earlier. The World Development Indicators (WDI) record a 2.9 percent fall in Puerto Rico's real GDP for 2017. That figure covers July 2016 to June 2017. Maria falls in the year labelled 2018, when GDP fell by 4.4 percent. In the neighbouring U.S. Virgin Islands, exposure to Maria peaked on the same day, but the storm belongs to GDP for 2017 (Figure~\ref{fig:maria}).

Matching Maria to GDP by calendar year pairs the storm with a decline that had already occurred in Puerto Rico. Any immediate loss would appear a year late. In economies that label GDP by the starting year of the reporting period, the same procedure can place a loss before the storm.

Studies of disaster costs differ on the timing of output losses. \citet{hsiangjina2014} find a gradual decline in income after cyclones that persists for twenty years. \citet{bodenstein2025} find that the largest storms reduce GDP early on, while smaller storms take about ten years to produce a similar loss. In \citet{kunze2021}, some sectors contract immediately and others later. After accounting for political upheaval, \citet{cavallo2013} find no significant effect even for extremely large disasters. A one-year dating error matters most for comparisons of the first two years.

We match tropical cyclones to GDP growth in 92 economies over 1980--2019. Of these, 15 report GDP for fiscal years that start in March, April, July or October. To establish which months each GDP observation covers, we compare WDI growth with quarterly accounts and national publications and trace changes across databases and releases.

We use the reporting calendar and storm histories to calculate where a calendar-year regression would place a loss confined to the storm's reporting year. We then compare the two ways of dating storms using observed growth. Other changes in output can offset or reinforce the effect of moving a storm from one year to another.

In a separate exercise, we impose a one-quarter loss in 24 economies and group the same quarterly GDP data into years with four different closing dates. Most exposure occurs between July and December. For years ending in June, calendar matching shifts almost the entire loss and recovery one year forward. For years ending in March, the estimates barely change.

In the full sample, 34 of 975 economy--storm pairs change year, accounting for 7 percent of exposure to hurricane-force winds. When we match storms to GDP reporting periods, exposure of the entire population is associated with growth 1.35 log points lower in the storm year. Calendar matching gives a decline of 1.33 log points. The gap is larger over four years (Section~\ref{sec:estimates}).

Among fiscal reporters, 61 percent of exposure changes year, always to a later label. In fiscal years alone, a uniform immediate loss per unit of exposure would appear partly in the storm year (16 percent) and mostly a year later (76 percent) under calendar matching. Without Puerto Rico, the next-year weight falls to 43 percent. Seven hurricanes there account for almost two-thirds of the exposure that moves. The growth estimates depend heavily on the year covering Hurricanes Irma and Maria.

We extend the comparison to storms, floods, droughts, heatwaves and cold spells using daily data from \citet{nguyen2026}. This exploratory analysis adjusts exposure dates for 543 observations in 16 of the 196 economies. Each global estimate for the current year changes by less than a fifth of its original standard error.

The same GDP label can refer to three different periods. Australian GDP labelled 2018 ends in June 2018 in the WDI, December 2018 in the International Monetary Fund's (IMF) \emph{World Economic Outlook} and June 2019 in the United Nations (UN) accounts and Penn World Table.

Studies of disasters \citep{felbermayr2014,bakkensen2026,botzen2019,klomp2014} and weather \citep{dell2012,dell2014} face a related problem. Averaging alone can change the dynamics of a series \citep{working1960,marcellino1999}. \citet{noy2009} weights disasters by the share of the calendar year left after onset. \citet{kim2022} use monthly data to capture short-lived effects.

\citet{burketanutama2019} match April--March temperatures to district accounts in India. \citet{auer2026} identifies the April--March basis of New Zealand's WDI series. The IMF lists exceptions to calendar reporting in its \emph{World Economic Outlook} (October 2026, online statistical appendix, Table~F). We trace reporting periods across economies and, following work on GDP revisions \citep{johnson2013}, across releases. We use the resulting calendar to measure how the choice of dates affects estimates at each lag.

\section{The months covered by annual GDP}
\label{sec:calendar}

\subsection{Fiscal years in the World Development Indicators}

The \emph{reporting period} covers the twelve months to which an annual GDP observation refers. The \emph{label} is the year printed beside it. Most economies report GDP by calendar year. We call those that use other twelve-month periods \emph{fiscal reporters}. Appendix Figure~\ref{fig:windows} compares the periods behind a common label.

The WDI use the starting year as the label for fiscal years ending before 30 June and the ending year for those ending on or after 30 June \citep{worldbankhelp}. India and Bangladesh illustrate the rule. The WDI label April 2019 to March 2020 in India as 2019 and July 2019 to June 2020 in Bangladesh as 2020. The World Bank's 1980 statistical volume already assigned fiscal years ending after 30 June to the year in which they ended \citep{worldtables1980}.

Government budgets can follow a different calendar from national accounts. The WDI list both calendars. In the 2010 printed edition, 17 economies with budget years ending outside December reported national accounts by calendar year. They included Canada, Japan, Thailand and the United States.

\subsection{Evidence on reporting periods}

Table~\ref{tab:windows} summarises the evidence for the 15 fiscal reporters in our sample.

\emph{Quarterly accounts.} We sum four consecutive quarters of real GDP for each of ten possible year ends, from September of the preceding year to December of the following year. We calculate annual growth from each series and compare it with WDI growth. In Australia, years ending in June reproduce 63 annual growth rates with a root mean squared error (RMSE) of 0.00 percentage points, compared with 1.31 for calendar years. The fit is nearly as close for New Zealand, Pakistan and Samoa. In India, April--March fits best, with an RMSE of 0.76 compared with 1.36 for calendar years. The April--March series matches closely in 2012--2021 and from 2023 onwards. The fit is weaker in 2022 and before 2012.

\emph{National publications.} We compare growth for named fiscal years with the December 2026 WDI. In five of the six comparisons in the table, growth matches more closely at the documented label than one year earlier or later. For Tonga, the central bank's 2019 series fits poorly both at the documented label (RMSE 3.50) and one year later (2.92). The latest national accounts reproduce WDI growth for all ten labels from 2016 to 2025 (Appendix~\ref{app:calendar}).

For Puerto Rico, the comparison in Table~\ref{tab:windows} covers 2016--2019. Earlier accounts support the same dates. Growth rates from the Planning Board for fiscal years 1991 to 2003 agree with WDI rates at the same label to within 0.01 percentage points. Nominal GDP for fiscal years 1985, 1990, 1995 and 2000 also matches the WDI figure at the same label (Appendix~\ref{app:calendar}).

\emph{Printed editions.} We examine 18 WDI volumes published between 1998 and 2017. For Ethiopia and Iran, the classification rests on documentation. For Bangladesh and Palau, Appendix~\ref{app:moved} adds comparisons with national growth rates. Some printed entries conflict with the data. The 1998 edition lists calendar years for Australia, Ethiopia, New Zealand and Puerto Rico. Three later editions do the same for Puerto Rico.

\begin{table}[tbp]
\centering
\caption{Evidence on GDP reporting periods in the World Development Indicators}
\label{tab:windows}
\footnotesize
\setlength{\tabcolsep}{4pt}
\begin{tabular}{lllcccl}
\toprule
& Labels & & \multicolumn{2}{c}{RMSE (years compared)} & Printed & Metadata \\ \cmidrule(lr){4-5}
Economy & used & Label $L$ covers & quarterly & official & editions & 2026 \\
\midrule
Iran & 1981--2019 & 21 Mar $L$ -- 20 Mar $L+1$ & -- & -- & 18 of 18 & yes \\
India & 1981--2019 & Apr $L$ -- Mar $L+1$ & 0.76 (18) & -- & 18 of 18 & yes \\
Myanmar & 1981--2019 & Apr $L$ -- Mar $L+1$ & -- & 0.04 (5) & 18 of 18 & no: year to Sep \\
New Zealand & 1981--2019 & Apr $L$ -- Mar $L+1$ & 0.00 (35) & -- & 15 of 18 & no: calendar year \\
Australia & 1980--2019 & Jul $L-1$ -- Jun $L$ & 0.00 (63) & -- & 17 of 18 & yes \\
Bangladesh & 1981--2019 & Jul $L-1$ -- Jun $L$ & -- & -- & 18 of 18 & yes \\
Ethiopia & 1981--2019 & 8 Jul $L-1$ -- 7 Jul $L$ & -- & -- & 17 of 18 & yes \\
Pakistan & 1981--2019 & Jul $L-1$ -- Jun $L$ & 0.05 (7) & -- & 18 of 18 & yes \\
Puerto Rico & 1981--2019 & Jul $L-1$ -- Jun $L$ & -- & 0.29 (4) & 14 of 18 & yes \\
Samoa & 2005--2019 & Jul $L-1$ -- Jun $L$ & 0.01 (8) & -- & 4 of 4 & yes \\
Tonga & 1983--2019 & Jul $L-1$ -- Jun $L$ & -- & 3.50 (8) & 4 of 4 & yes \\
Haiti & 1981--2019 & Oct $L-1$ -- Sep $L$ & -- & 0.03 (4) & 18 of 18 & yes \\
Marshall Islands & 2006--2019 & Oct $L-1$ -- Sep $L$ & -- & 0.61 (3) & 4 of 4 & yes \\
Micronesia & 1997--2019 & Oct $L-1$ -- Sep $L$ & -- & 0.13 (3) & 4 of 4 & yes \\
Palau & 2002--2019 & Oct $L-1$ -- Sep $L$ & -- & -- & 4 of 4 & yes \\
\bottomrule
\end{tabular}\space{}
\tablenotes{$L$ denotes the year label. ``Labels used'' gives the range of growth observations in the main sample. RMSE measures the difference between WDI growth and growth over the stated period in percentage points. Parentheses give the number of years compared. ``Quarterly'' uses sums of quarterly GDP from the IMF, or the OECD for New Zealand. ``Official'' compares growth for named fiscal years with the December 2026 WDI. ``Printed editions'' counts the volumes for 1998, 1999, 2001--2004 and 2006--2017 that report the stated period among those listing the economy. Appendix~\ref{app:calendar} documents exceptions. The last column records agreement with the December 2026 WDI metadata. Samoa reports by calendar year before 2000.}
\end{table}

For New Zealand, the 2016 and 2017 editions and current metadata all specify calendar years. Across 35 labels, however, WDI growth matches April--March growth with an RMSE of 0.00, compared with 0.58 for calendar years. The editions from 1999 to 2015 and \citet{auer2026} also give April--March.

For Myanmar, current metadata give 30 September as the year end. All 18 editions and a World Bank report of June 2024 support April--March. Appendix~\ref{app:calendar} discusses the transition year.

Samoa reported by calendar year through 1999 and for years ending in June from 2004 onwards. We omit the intervening years because the dates are uncertain. We also omit Nauru, where only the current metadata identify the period. Palau enters in 2002. Appendix~\ref{app:calendar} gives the sources for each economy.

We follow the WDI in treating the remaining 77 economies as calendar-year reporters. Of these, 25 fit the calendar year best in the quarterly comparison. They account for 26 percent of the group's hurricane-force exposure. A further 24 have a calendar entry in at least one printed edition.

We use the WDI calendar-year default for 28 economies. These 28 account for 64 percent of the group's exposure, or 56 percent of the full panel's. National tables and agency documentation specify calendar years for 26 of the 28, covering 98 percent of their exposure. Coverage varies by year. UN calendar-year growth agrees within 0.05 log points for observations accounting for 62 percent of the exposure in these 28 economies (Appendix~\ref{app:calendar}).

\subsection{Differences across databases and releases}
\label{sec:databases}

Table~\ref{tab:databases} extends the quarterly comparison to the UN main aggregates, the IMF \emph{World Economic Outlook} and version 11.0 of the Penn World Table \citep{feenstra2015, pwt2025}. Australia illustrates two sources of disagreement. The UN and the Penn World Table cover the same fiscal year as the WDI but label it by its starting year. The \emph{World Economic Outlook} covers a different period, January to December.

For New Zealand, only the \emph{World Economic Outlook} reports calendar years. The other three cover April to March. For Samoa, the UN reports calendar years, while the WDI and the \emph{World Economic Outlook} use years ending in June. India's labels have the same meaning in all four databases.

\citet{hsiangjina2014} use both the Penn World Table and the WDI, \citet{bodenstein2025} use the WDI, and \citet{nguyen2026} use the Global Macro Database. Each study's matching procedure determines how it dates exposure.

\begin{figure}[tbp]
\centering
\includegraphics[width=\textwidth]{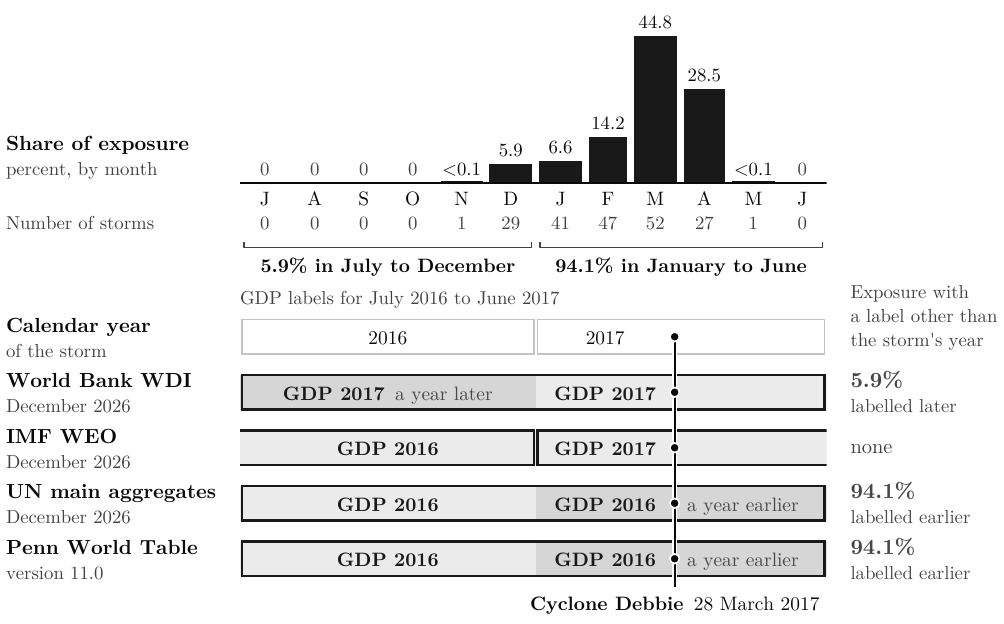}
\caption{How four databases date cyclone exposure in Australia}
\label{fig:australia}
\fignotes{The bars show the monthly distribution of Australian exposure to winds of at least 34 knots over 1980--2019. The rows below apply each database's convention to the same twelve months. The percentages on the right refer to all years in the sample. The vertical line marks Cyclone Debbie.}
\end{figure}

Most cyclones reach Australia between December and April. As Figure~\ref{fig:australia} shows, matching by calendar year assigns 6 percent of Australia's exposure to winds of at least 34 knots to the wrong GDP year under WDI labels. Under UN and Penn World Table labels, the share rises to 94 percent.

Reporting conventions also change across releases of the same database. In the 24 WDI releases from September 1991 to April 2008, the WDI label Australian fiscal years by the year in which they begin.\footnote{In 18 releases the best-fitting window ends in June of the following calendar year. In six it ends one quarter later.} Since September 2008, all releases except that of April 2010 have used the year in which they end.

For Mauritius, the reporting period itself changes. The 13 releases from April 2003 to October 2009 report growth for years ending in June. Later releases use calendar years. Replicating an earlier study therefore requires the reporting calendar for the release it used.

\begin{table}[tbp]
\centering
\caption{GDP reporting periods and exposure dates in four databases}
\label{tab:databases}
\footnotesize
\setlength{\tabcolsep}{3.5pt}
\begin{tabular}{lllcccc}
\toprule
& & & Labels & \multicolumn{2}{c}{RMSE} & Exposure \\ \cmidrule(lr){5-6}
Economy & Database & Label $L$ covers & tested & best window & calendar & moved, \% \\
\midrule
Australia & WDI & Jul $L-1$ -- Jun $L$ & 1962--2024 & 0.00 & 1.31 & 6 \\
 & UN main aggregates & Jul $L$ -- Jun $L+1$ & 1971--2024 & 0.08 & 1.23 & 94 \\
 & World Economic Outlook & Jan $L$ -- Dec $L$ & 1980--2024 & 0.22 & 0.22 & 0 \\
 & Penn World Table 11.0 & Jul $L$ -- Jun $L+1$ & 1962--2023 & 0.08 & 1.37 & 94 \\
\addlinespace
New Zealand & WDI & Apr $L$ -- Mar $L+1$ & 1990--2024 & 0.00 & 0.58 & 87 \\
 & UN main aggregates & Apr $L$ -- Mar $L+1$ & 1990--2024 & 0.07 & 0.78 & 87 \\
 & World Economic Outlook & Jan $L$ -- Dec $L$ & 1990--2024 & 0.02 & 0.02 & 0 \\
 & Penn World Table 11.0 & Apr $L$ -- Mar $L+1$ & 1990--2023 & 0.28 & 0.82 & 87 \\
\addlinespace
Samoa & WDI & Jul $L-1$ -- Jun $L$ & 2016--2023 & 0.01 & 4.93 & 23 \\
 & UN main aggregates & Jan $L$ -- Dec $L$ & 2016--2023 & 0.00 & 0.00 & 0 \\
 & World Economic Outlook & Jul $L-1$ -- Jun $L$ & 2016--2023 & 0.00 & 4.94 & 23 \\
\addlinespace
India & WDI & Apr $L$ -- Mar $L+1$ & 2007--2024 & 0.76 & 1.36 & 0 \\
 & UN main aggregates & Apr $L$ -- Mar $L+1$ & 2007--2024 & 0.90 & 1.42 & 0 \\
 & World Economic Outlook & Apr $L$ -- Mar $L+1$ & 2007--2024 & 0.78 & 1.37 & 0 \\
 & Penn World Table 11.0 & Apr $L$ -- Mar $L+1$ & 2007--2023 & 0.91 & 1.44 & 0 \\
\bottomrule
\end{tabular}\space{}
\tablenotes{We compare published annual growth with growth calculated from four quarters of GDP. ``Best window'' refers to the period in the third column. RMSE is in percentage points. The final column gives the share of exposure to winds of at least 34 knots in 1980--2019 for which the GDP label differs from the storm's calendar year. For Samoa we apply the current reporting period to all years. The Penn World Table excludes Samoa.}
\end{table}

\section{The effect of matching by calendar year}
\label{sec:theory}

\subsection{Measuring the shift across years}
The same storm can enter two regressions at different lags even when the GDP series is identical. We measure this shift using the storm histories and the structure of the panel.

Let $e_{id}$ denote exposure to storms in economy $i$ on date $d$. The \emph{reporting-period match} sums daily exposure over $P_i(t)$, the twelve months covered by GDP labelled $t$. The \emph{calendar-year match} sums exposure from January to December of year $t$. For lag $k$, we move each window back $k$ years. The two measures are
\begin{equation}
x^{r}_{it,k}=\sum_{d\,\in\,P_i(t)-k\text{ years}} e_{id},
\qquad
x^{c}_{it,k}=\sum_{d\,\in\,\text{calendar year }t-k} e_{id}.
\label{eq:match}
\end{equation}
We relate growth to exposure in the current year, two future years and three previous years,
\begin{equation}
y_{it}=\sum_{k=-2}^{3}\beta_k x_{it,k}+\alpha_i+\lambda_t+u_{it},
\label{eq:model}
\end{equation}
where $y_{it}$ is 100 times the change in the logarithm of real GDP. The fixed effects $\alpha_i$ and $\lambda_t$ account for differences across economies and across year labels. Negative values of $k$ denote leads. These coefficients measure the association between growth and storms that have yet to occur.

Let $X_r$ and $X_c$ contain the six exposure variables under the reporting and calendar matches, respectively. The matrix $M$ removes the fixed effects. For the next result, we assume that equation~\eqref{eq:model} holds for the reporting-period match and that the errors have mean zero conditional on both exposure histories and the fixed effects. The expected least-squares estimate under calendar matching is then
\begin{equation}
E\left[b_c \mid X_r,X_c\right]=\Gamma\beta,
\qquad
\Gamma=\left(X_c'MX_c\right)^{-1}X_c'MX_r .
\label{eq:gamma}
\end{equation}
Each column of $\Gamma$ traces a response to exposure in a single reporting period. For example, $\Gamma_{10}$ gives the coefficient one year after the storm if the response is one in the storm's reporting period and zero in every other period. More generally, $\Gamma_{jk}$ gives the coefficient at lag $j$ for a unit response at lag $k$. These projection weights can be negative and need not sum to one \citep{mizonrichard1986}. The five-index analysis in Section~\ref{sec:published} also conditions on lagged growth.

For observed growth, we define the gap as the calendar-year estimate minus the reporting-period estimate. Least squares gives the exact decomposition
\begin{equation}
b_c-b_r=(\Gamma-I)b_r+(X_c'MX_c)^{-1}X_c'M\hat u_r,
\label{eq:actual}
\end{equation}
where $\hat u_r$ is the residual from the reporting-period regression. The first term measures how changing the dates redistributes the fitted response across years. The second measures the association between calendar-year exposure and the part of growth left unexplained by the reporting-period model. These terms can offset each other even when many storms change year.

\subsection{The direction of the timing error}

For fiscal reporters, annual exposure has two components. One comes from storms that keep their calendar label and the other from storms that change label. In this illustration, each component has a stable variance and no serial correlation. The components are uncorrelated at every lead and lag. We work with a population regression, ignore sample boundaries and the estimation of fixed effects, and set coefficients outside the specified lag range to zero.

When the label is the year in which the reporting period ends, storms after the closing date belong to the next GDP year. Let $\pi$ denote the share of exposure variance due to storms that change label. The expected calendar-year coefficient is
\begin{equation}
E[b_k]=(1-\pi)\beta_k+\pi\beta_{k-1}.
\label{eq:june}
\end{equation}
The calendar-year regression assigns a fraction $1-\pi$ of the immediate response to the storm year and a fraction $\pi$ to the following year. The storm-year coefficient also picks up a fraction $\pi$ of $\beta_{-1}$, the coefficient for the year before the storm.
The direction reverses for years labelled by their starting date. When the reporting period starts in April, storms from January to March belong to the previous GDP label. The expected coefficient becomes
The direction reverses when the reporting period opens within the label year. For a year starting in April, storms in January through March belong to the previous label. In this case,
\begin{equation}
E[b_k]=(1-\pi)\beta_k+\pi\beta_{k+1}.
\label{eq:april}
\end{equation}
Part of the immediate response now appears before the storm, at $k=-1$. This pattern can look like anticipation or a failed placebo test.

Let $\omega$ denote the share of variation in current exposure that fiscal-year observations contribute after we remove the fixed effects. Let $\Gamma^{f}_{00}$ denote the weight on an immediate response in the storm year for those observations. Ignoring covariance across lags gives the pooled approximation
\begin{equation}
\Gamma_{00}\approx 1-\omega\left(1-\Gamma^{f}_{00}\right).
\label{eq:pooled}
\end{equation}
This approximation works best when residual exposure has similar variance under both matches and correlations across lags are small. More generally, $\omega$ need not bound the size of the distortion.

\subsection{Annual growth after a permanent fall in output}
\label{sec:aggregation}

Annual aggregation can also make an immediate loss appear delayed. A storm that permanently lowers output by $\delta$ percent with a fraction $r$ of the reporting year left reduces annual output by about $r\delta$ percent in that year. The following year bears the full loss of $\delta$ percent relative to the original path. Growth therefore falls by about $r\delta$ points in the storm year and $(1-r)\delta$ in the next. A storm late in the year produces the larger fall in growth in the second year, even with the dates aligned.

For a disaster that begins in month $m$ of a calendar year, \citet{noy2009} accounts for the time left in the year with the weight $r=(12-m)/12$. Assigning the storm to the wrong year can shift both parts of the growth response. We first isolate the effect of dating with equation~\eqref{eq:gamma}, then examine how dating and annual aggregation interact for a permanent loss.

\section{Cyclone exposure, GDP growth and statistical inference}
\label{sec:data}

\emph{Storms.} We use all basins in the International Best Track Archive for Climate Stewardship (IBTrACS, version 4r01) from the 1974 season through December 2026 \citep{knapp2010, gahtan2024}. We estimate maximum wind speeds at populated locations with a parametric wind field based on \citet{holland2008}. We use the 0.1-degree cells and 2015 populations in the TCE-DAT cyclone exposure data \citep{geiger2018}, supplemented by populated places from GeoNames in economies outside TCE-DAT. We hold population weights fixed so that changes in settlement after a storm cannot alter measured exposure. Appendix~\ref{app:wind} describes the wind field and compares our estimates with TCE-DAT.

Our main measure, \emph{64-knot exposure}, is the share of residents exposed to winds of at least 64 knots, the threshold for hurricane force. A value of one means that the entire population faces winds at or above this threshold. We refer to this as \emph{full exposure}. A second measure, \emph{34-knot exposure}, uses the lower threshold of 34 knots.

The \emph{damage index} averages the wind-damage function of \citet{emanuel2011} across locations, weighting by population. Damage is zero below a threshold and approaches one at very high wind speeds. We use the defaults in \citet{eberenz2021}, a threshold of 25.7 metres per second and a speed of 74.7 metres per second at which half the value is lost.

We date each storm separately for each economy. The date is the local solar day on which population-weighted wind power peaks. We measure power by the cube of wind speed and sum exposures when several storms occur in the same period. The resulting data cover 5,052 economy--storm pairs from 2,471 storms in 102 economies.

\emph{GDP.} We convert real GDP growth in the December 2026 WDI \citep{wdi2026} to log changes. The sample includes economies with storm exposure, WDI growth and an assigned reporting period. The sample comprises 3,291 observations on 92 economies with labels from 1980 to 2019. Mean growth is 3.4 log points and the standard deviation is 5.1. The 15 fiscal reporters contribute 498 fiscal-year observations. We end the main sample in 2019 because the pandemic recession falls under different labels across reporting calendars. A sensitivity check includes later years.

The UN reports growth for the same months for 3,107 observations. Its growth rate differs from the WDI rate by more than five log points in 113 cases. In just two of these years, winds of at least 64 knots reached more than 5 percent of the population.

The first case is Puerto Rico in the year labelled 1990, which includes Hurricane Hugo. The WDI report a 2.8 percent decline. The UN, the \emph{World Economic Outlook} and every WDI release from 1997 to 2013 report a 3.8 percent increase. The second is the Turks and Caicos Islands in 2017, the year of Hurricane Irma. The WDI report growth of 75 percent and the UN a decline of 2.5 percent.

We therefore compare published WDI growth with an alternative series for Puerto Rico. The alternative uses UN growth through 1990 and Planning Board growth for 1991--2015. Table~\ref{tab:sensitivity} also uses UN growth across economies.

\emph{Inference.} We cluster standard errors by economy. Adding a second cluster dimension for label year \citep{cameron2011} raises conventional standard errors by 2 percent at the median. A few economies account for much of the exposure. In this setting, tests based on conventional clustered errors can reject too often \citep{mackinnon2023}.

For the main fiscal estimates we use the cluster jackknife. We drop one economy at a time and refit both regressions. We include calendar reporters in this procedure because the regressions share year effects. For each coefficient or gap we sum the squared changes from the full estimate, multiply by $(G-1)/G$ for $G$ economies and take the square root.

We also report a restricted wild cluster bootstrap \citep{cameron2008} with six-point weights \citep{webb2023}. For a placebo comparison we adapt the randomisation approach of \citet{mackinnonwebb2020}. For each basin, we shift the entire storm history by a random number of years on a cycle running from 1976 through 2022. We re-estimate the model and compare the observed estimate with 1,999 placebo estimates. Shifting entire years preserves storm seasons and clustering within each basin. Sample boundaries and changes in reporting periods can affect which storms change label.

The rotation rank $R$ is the fraction of draws, including the original, for which the statistic is at least as large in absolute value as the observed statistic. A formal test of no storm effect requires exchangeability across shifts. Rotations also break any response common to both matches, so the ranks cannot test equality of the coefficients. We use paired standard errors for the differences. The conventional calculation combines each economy's contributions to both estimates. The jackknife uses the change in the gap after each deletion.

\section{Cyclone exposure across GDP years}
\label{sec:incidence}

\subsection{Storm dates and the end of the reporting year}

\begin{figure}[tbp]
\centering
\includegraphics[width=\textwidth]{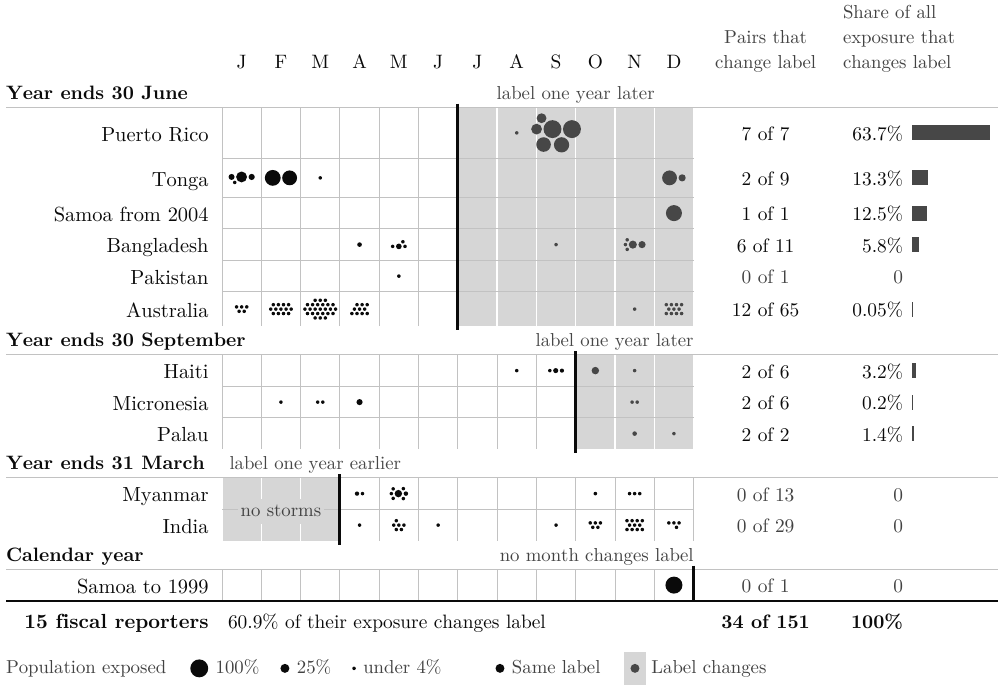}
\caption{Storm season and the end of the reporting year}
\label{fig:moved}
\fignotes{Each dot represents one economy--storm pair with 64-knot exposure. Area indicates the population share exposed, with a minimum size for shares below 4 percent. Grey months change label. The right column gives each economy's share of the exposure that changes label. Four fiscal reporters have no qualifying pairs. Samoa appears under each of its reporting periods.}
\end{figure}

Across the full sample, 34 of 975 economy--storm pairs with 64-knot exposure change year when we match storms to the reporting period (Table~\ref{tab:incidence}). They account for 6.9 percent of exposure. Among fiscal reporters, 34 of 151 pairs change year and account for 60.9 percent of exposure. Storms that change year tend to expose a large share of the population. Puerto Rico's hurricane season peaks in September, soon after the fiscal year closes. Several of the most severe cyclones in Samoa and Tonga struck in December (Figure~\ref{fig:moved}).

All 34 pairs move to a later label. The GDP year assigned by the calendar match had closed between 4 and 183 days before the storm, with a median gap of 146 days. India and Myanmar have no qualifying storms between January and March, the months that would move to an earlier label. New Zealand has storms in these months, but none brought 64-knot winds to populated areas.

Seven hurricanes in Puerto Rico account for 64 percent of the exposure that changes year. Two cyclones in Tonga account for 13 percent and one in Samoa for another 13 percent. The concentration in Puerto Rico limits the conclusions we can draw about other fiscal reporters.\footnote{Our internal plan of 23 December 2026 was unregistered. It required at least 30 storms in five or more economies to change label, with no economy contributing over half the exposure that moved. The sample meets the first two conditions, with 33 storms in eight economies. Puerto Rico exceeds the concentration limit. We chose 64-knot exposure after tabulating exposure and before estimating growth responses because the damage index was even more concentrated.}

\begin{table}[tbp]
\centering
\caption{Storms assigned to a different year under the reporting-period match}
\label{tab:incidence}
\small
\setlength{\tabcolsep}{5pt}
\begin{tabular}{lccccccc}
\toprule
& & \multicolumn{4}{c}{Label differs from storm year} & \multicolumn{2}{c}{Direction} \\ \cmidrule(lr){3-6}\cmidrule(lr){7-8}
Index & Events & events & economies & \% of events & \% of exposure & later & earlier \\
\midrule
\multicolumn{8}{l}{\textit{All economies (92)}} \\
64-knot exposure & 975 & 34 & 8 & 3.5 & 6.9 & 34 & 0 \\
Damage index & 1,063 & 35 & 9 & 3.3 & 6.7 & 34 & 1 \\
34-knot exposure & 3,269 & 119 & 10 & 3.6 & 4.8 & 107 & 12 \\
\addlinespace
\multicolumn{8}{l}{\textit{Fiscal reporters (15)}} \\
64-knot exposure & 151 & 34 & 8 & 22.5 & 60.9 & 34 & 0 \\
Damage index & 149 & 35 & 9 & 23.5 & 61.4 & 34 & 1 \\
34-knot exposure & 543 & 119 & 10 & 21.9 & 46.8 & 107 & 12 \\
\bottomrule
\end{tabular}\space{}
\tablenotes{We include a pair if either label falls in the economy's estimation sample for 1980--2019. The lower panel groups economies by whether they ever report by fiscal year and includes Samoa's earlier calendar years. Restricting the denominator to fiscal years raises the 64-knot share to 66.6 percent. Exposure shares weight each pair by its index value. ``Later'' means that the GDP label follows the storm's calendar year. We count pairs for the damage index if the index exceeds $10^{-6}$.}
\end{table}

\subsection{An immediate response in a calendar-year regression}

Table~\ref{tab:transfer} traces a response proportional to exposure and confined to the reporting year of the storm. In the full panel, 91 percent stays in the storm year and 8 percent appears one year later. For fiscal reporters alone, the shares are 16 and 76 percent. Fiscal-year observations supply just 11 percent of the variation in own-year 64-knot exposure. Substituting $\omega=0.11$ and $\Gamma^{f}_{00}=0.16$ into equation~\eqref{eq:pooled} gives 0.91, the full-panel value in the table.

The estimate for fiscal reporters uses 498 fiscal-year observations. Its next-year weight falls from 76 to 43 percent when we omit Puerto Rico and rises to 99 percent when we omit Tonga. The other 13 omissions give weights from 73.9 to 76.5 percent. Figure~\ref{fig:transfer} allows separate coefficients for fiscal years within the full regression. The corresponding weights are 77, 43 and 99 percent.

The estimate also depends on how we measure wind speeds. For Irma, modelled exposure in Puerto Rico is 72 percent. The San Juan National Weather Service reports mostly tropical-storm-force sustained winds on the main island. Setting Puerto Rico's Irma exposure to zero leaves a fiscal next-year weight of 68 percent and a pooled storm-year gap of 0.01. On matched storms through 2015, the fiscal share moving between years falls from 58 to 44 percent with TCE-DAT (Appendix~\ref{app:wind}).

The share that stays in the storm year is 95 percent among low- and middle-income economies and 97 percent among economies with populations below 1.5 million. In Latin America and the Caribbean, a region often studied separately \citep{hsiang2010, strobl2012}, the share is 84 percent, largely because of Puerto Rico. In South Asia it is just 19 percent. The regional sample contains four economies, and Bangladesh supplies most of the exposure.

Under UN labels, 92 percent of an immediate response stays in the storm year in the global panel. The UN assigns Australia's fiscal years to the preceding label and reports calendar years for Samoa. Cyclones reach a small share of Australia's population, so Australia contributes less than 0.1 percent of the variation in each exposure measure.

\subsection{A permanent loss of output}

\begin{figure}[tbp]
\centering
\includegraphics[width=\textwidth]{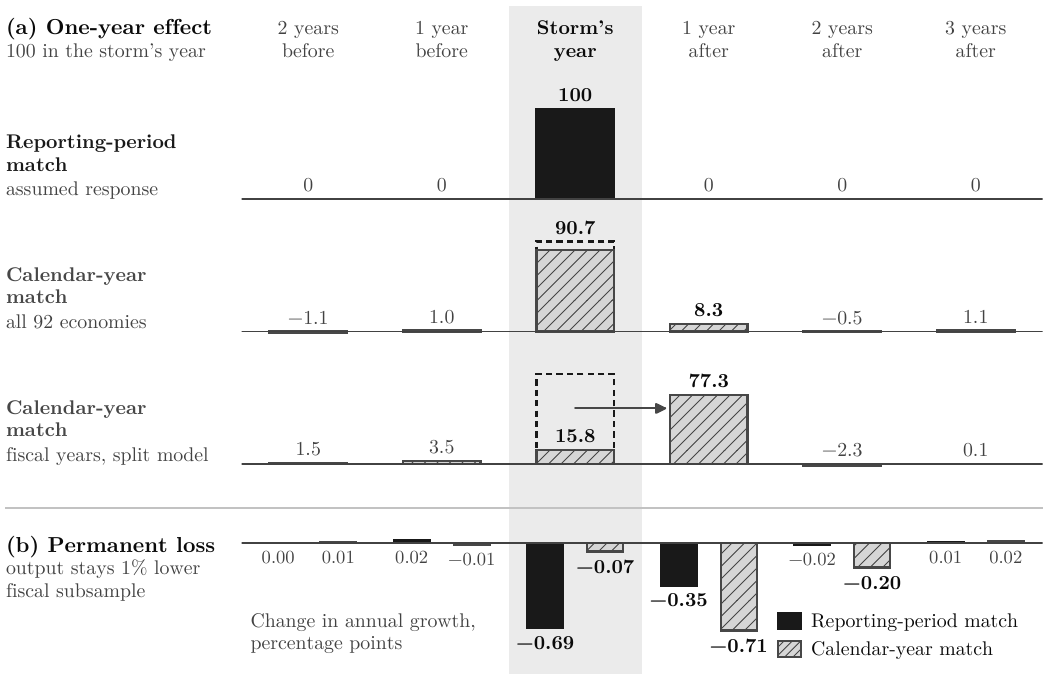}
\caption{Timing of a one-year response and a permanent loss under calendar matching}
\label{fig:transfer}
\fignotes{Panel (a) sets the response to 64-knot exposure in the storm's reporting year to 100 and all other responses to zero. Hatched bars are signed weights from $\Gamma$, in percent. The fiscal row uses separate coefficients for fiscal-year observations in the full regression. Table~\ref{tab:transfer} instead estimates the last row on fiscal reporters alone. Panel (b) assumes a permanent one percent output loss at full exposure among fiscal reporters. Neither panel uses observed GDP.}
\end{figure}

Figure~\ref{fig:transfer} compares a response confined to one year with the permanent loss described in Section~\ref{sec:aggregation}. In panel (b), every storm permanently lowers output by one percent at full exposure. For fiscal reporters, the reporting-period match shows growth falling by 0.69 points in the storm year and 0.35 in the next. The calendar match spreads the decline over three years, with falls of 0.07, 0.71 and 0.20 points. Calendar matching moves the largest decline from the storm year to the following year.

In the full panel, the same exercise gives declines of 0.41 and 0.60 points under the reporting-period match and 0.34, 0.64 and 0.02 under the calendar match. Here the larger fall in growth comes in the second year under either match. In calendar-year economies, an exposure-weighted average of only 37 percent of the year remains when a storm strikes. Most of the permanent loss therefore enters the following year's growth rate.

\begin{table}[tbp]
\centering
\caption{Fraction of a storm-year response recorded at lags 0 and 1 under calendar matching}
\label{tab:transfer}
\footnotesize
\setlength{\tabcolsep}{3.5pt}
\begin{tabular}{lccccccccccc}
\toprule
& \multicolumn{2}{c}{Economies} & \multicolumn{3}{c}{64-knot exposure} & \multicolumn{3}{c}{Damage index} & \multicolumn{3}{c}{34-knot exposure} \\ \cmidrule(lr){2-3}\cmidrule(lr){4-6}\cmidrule(lr){7-9}\cmidrule(lr){10-12}
Sample & all & fiscal & $\omega$ & lag 0 & lag 1 & $\omega$ & lag 0 & lag 1 & $\omega$ & lag 0 & lag 1 \\
\midrule
All economies & 92 & 15 & 0.11 & 0.91 & 0.08 & 0.06 & 0.95 & 0.04 & 0.09 & 0.97 & 0.04 \\
Low and middle income & 56 & 11 & 0.11 & 0.95 & 0.05 & 0.03 & 0.99 & 0.01 & 0.17 & 0.99 & 0.02 \\
Population below 1.5 million & 39 & 5 & 0.05 & 0.97 & 0.02 & 0.02 & 1.00 & 0.00 & 0.03 & 0.99 & 0.01 \\
Latin America and Caribbean & 32 & 2 & 0.15 & 0.84 & 0.15 & 0.09 & 0.93 & 0.06 & 0.16 & 0.94 & 0.08 \\
East Asia and Pacific & 32 & 8 & 0.11 & 0.95 & 0.04 & 0.03 & 1.00 & 0.00 & 0.05 & 0.99 & 0.01 \\
South Asia & 4 & 2 & 0.84 & 0.19 & 0.83 & 0.84 & 0.73 & 0.28 & 0.62 & 0.49 & 0.49 \\
Pacific, population below 1.5 million & 16 & 5 & 0.16 & 0.93 & 0.06 & 0.03 & 1.00 & 0.00 & 0.07 & 0.98 & 0.01 \\
Fiscal reporters only & 15 & 15 & 1.00 & 0.16 & 0.76 & 1.00 & 0.09 & 0.78 & 1.00 & 0.56 & 0.52 \\
\bottomrule
\end{tabular}\space{}
\tablenotes{The columns for lags 0 and 1 report elements of $\Gamma$ in equation~\eqref{eq:gamma} for each sample. $\omega$ is the share of within-variation in own-year exposure from fiscal-year observations. ``Fiscal'' counts fiscal reporters. We use the World Bank's December 2026 income groups and regions, which place Pakistan in the Middle East and North Africa. These calculations use no GDP values.}
\end{table}

\section{GDP growth around tropical cyclones}
\label{sec:estimates}

\begin{figure}[tbp]
\centering
\includegraphics[width=\textwidth]{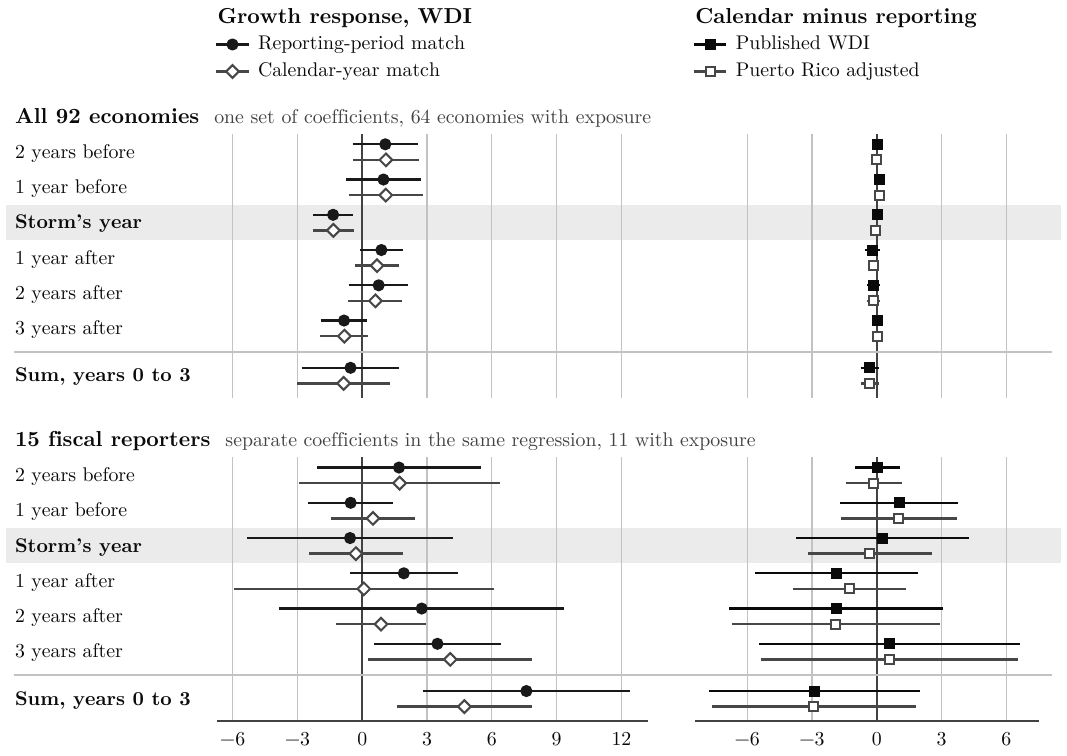}
\caption{Estimated growth responses to cyclones and differences between the two matches}
\label{fig:estimates}
\fignotes{The left panel uses published WDI growth. The right panel shows calendar minus reporting, first with published growth and then with adjusted growth for Puerto Rico. With published growth, the pooled gap is 0.01 log points in the storm year, $-0.20$ a year later and $-0.32$ over years 0 to 3 (paired standard errors 0.09, 0.19 and 0.22). Estimates refer to full exposure. Lines extend 1.96 standard errors in each direction. The fiscal estimates use jackknife standard errors.}

\end{figure}

We now use observed GDP growth. Table~\ref{tab:main} and Figure~\ref{fig:estimates} compare the estimates for 64-knot exposure. We report each gap as the calendar-year estimate minus the reporting-period estimate, in log points at full exposure.

\begin{table}[tbp]
\centering
\caption{Growth and exposure to 64-knot winds under the two matches}
\label{tab:main}
\footnotesize
\setlength{\tabcolsep}{4pt}
\begin{tabular}{lccccccccc}
\toprule
&\multicolumn{3}{c}{All, WDI}&\multicolumn{3}{c}{Fiscal, WDI}&\multicolumn{3}{c}{Fiscal, adjusted}\\ \cmidrule(lr){2-4}\cmidrule(lr){5-7}\cmidrule(lr){8-10}
Lag $k$ & Rep. & Cal. & Gap & Rep. & Cal. & Gap & Rep. & Cal. & Gap \\
\midrule
$-2$ & 1.07 & 1.10 & 0.03 & 1.70 & 1.73 & 0.03 & 1.56 & 1.43 & $-$0.13 \\
 & (0.77) & (0.78) & (0.03) & (1.93) & (2.38) & (0.52) & (2.08) & (2.69) & (0.67) \\
$-1$ & 0.98 & 1.09 & 0.11 & $-$0.53 & 0.50 & 1.03 & $-$0.66 & 0.36 & 1.02 \\
 & (0.88) & (0.87) & (0.13) & (1.00) & (0.99) & (1.40) & (0.92) & (0.88) & (1.37) \\
0 & $-$1.35 & $-$1.33 & 0.01 & $-$0.56 & $-$0.29 & 0.27 & $-$0.09 & $-$0.41 & $-$0.32 \\
 & (0.48) & (0.48) & (0.09) & (2.44) & (1.10) & (2.04) & (1.96) & (1.14) & (1.46) \\
1 & 0.89 & 0.69 & $-$0.20 & 1.93 & 0.07 & $-$1.85 & 1.76 & 0.48 & $-$1.28 \\
 & (0.51) & (0.53) & (0.19) & (1.27) & (3.07) & (1.92) & (1.43) & (2.63) & (1.34) \\
2 & 0.76 & 0.61 & $-$0.15 & 2.75 & 0.87 & $-$1.88 & 2.58 & 0.68 & $-$1.90 \\
 & (0.69) & (0.64) & (0.14) & (3.37) & (1.07) & (2.53) & (3.13) & (0.89) & (2.46) \\
3 & $-$0.84 & $-$0.82 & 0.02 & 3.48 & 4.08 & 0.59 & 3.30 & 3.88 & 0.58 \\
 & (0.55) & (0.57) & (0.13) & (1.49) & (1.94) & (3.08) & (1.68) & (1.68) & (3.04) \\
\addlinespace
Sum, 0 to 3 & $-$0.54 & $-$0.86 & $-$0.32 & 7.60 & 4.73 & $-$2.87 & 7.55 & 4.63 & $-$2.92 \\
 & (1.15) & (1.11) & (0.22) & (2.44) & (1.59) & (2.49) & (2.46) & (1.65) & (2.41) \\
\bottomrule
\end{tabular}\space{}
\tablenotes{Rep. and Cal. match exposure to reporting periods and calendar years. The gap is calendar minus reporting, in log points at full exposure. The sample covers 3,291 observations on 92 economies. Of the 64 economies with 64-knot exposure in the estimation window, 11 have exposure in fiscal-year observations. The last group adjusts Puerto Rico's GDP (Section~\ref{sec:data}). Standard errors in parentheses use economy clusters for pooled estimates and the economy jackknife for both fiscal panels.}
\end{table}

\subsection{Estimates for all 92 economies}

Under the reporting-period match, exposure of the entire population to hurricane-force winds is associated with growth 1.35 points lower in the storm year (clustered standard error 0.48). Under the calendar match the decline is 1.33 points. The difference, calculated before rounding, is 0.01 log points with a standard error of 0.09. The largest difference at any single lag occurs at lag 1, where the estimates are 0.89 and 0.69.

Over lags 0 to 3 the sum is $-0.54$ under the reporting-period match and $-0.86$ under the calendar match. The cumulative gap is $-0.32$ log points (paired standard error 0.22). The rotation rank for the difference is 0.05. For the other exposure measures, the corresponding ranks are 0.24 and 0.31.

The small storm-year gap conceals two offsetting changes. With common slopes, equation~\eqref{eq:actual} separates the contribution of the fitted response from that of unexplained growth. Reallocating the fitted response raises the coefficient by 0.214 log points. Projecting the residuals on calendar exposure subtracts 0.201, leaving 0.013. Over four years the fitted response alone implies a change of $+0.12$, opposite in sign to the observed gap.

The decomposition changes when we allow separate slopes for fiscal years in the reporting-period regression. Applying both pooled regressions to these fitted values gives a storm-year gap of $-0.03$ and a cumulative gap of $-0.28$. The fitted response now accounts for most of the cumulative gap.

The estimated decline in the storm year varies more across samples than it does across calendars. For the reporting-period estimate, the clustered $p$-value is 0.006, the bootstrap $p$-value is 0.010 and the rotation rank is 0.06.

The estimate varies from $-0.81$ for labels 1990--2019 to $-0.20$ for 1980--2024. Using UN growth gives $-1.66$ (Table~\ref{tab:sensitivity}). Across the variants in that table, the difference between matches at lag 0 stays between $-0.09$ and 0.06. Adjusting Puerto Rico's growth series changes the pooled gap to $-0.05$. Appendix~\ref{app:other} also examines alternative wind measures and the evidence for calendar-year reporting.

We also estimate a model in which the loss begins on the day of the storm and persists (Section~\ref{sec:aggregation}). The estimated loss is 0.14 percent of GDP under the reporting-period match and 0.22 percent under the calendar match. Both standard errors are 0.55 (Appendix~\ref{app:fit}).

\subsection{Estimates for fiscal reporters}

Among fiscal reporters, the estimated gaps are larger and less precise. With published WDI growth, the gap is 0.27 in the storm year and $-1.85$ a year later. Adjusting Puerto Rico's growth changes the gaps to $-0.32$ and $-1.28$. The jackknife standard errors are 2.04 and 1.92 for the published series, compared with conventional clustered errors of 0.89 and 1.05. For the adjusted series they are 1.46 and 1.34.

Puerto Rico's GDP for 2018 covers both Irma and Maria. Dropping just that observation changes the two gaps to $-1.24$ and $-0.08$ with published growth and to $-2.33$ and 0.90 with adjusted growth. Appendix~\ref{app:other} gives the jackknife standard errors. Omitting Puerto Rico altogether gives $-1.69$ and $-0.29$ under either series.

If a loss of 1.35 log points occurred only in the storm year, the separate fiscal weights imply gaps of $+1.14$ at lag 0 and $-1.04$ at lag 1. With all fiscal reporters, neither GDP series distinguishes that pattern from zero.

With WDI growth the fiscal coefficients over years 0 to 3 sum to 7.60 (jackknife standard error 2.44) with reporting dates and 4.73 (1.59) with calendar dates. These positive associations do not establish that storms raise output.

\subsection{Evidence from regression fit}

Shifting all fiscal periods by up to twelve months changes the residual sum of squares by less than 0.1 percent (Figure~\ref{fig:offset}). In some samples the calendar variables help explain growth even after we include the reporting-period variables (Table~\ref{tab:alignment}). Differences in responses across economies can also affect the fit. We use national accounts to establish the dates (Appendix~\ref{app:fit}).

\section{The same quarterly GDP data under four year ends}
\label{sec:quarterly}

We group the same quarters of real GDP into years ending in June, September, March or December. Each economy must have at least eight years of growth under all four definitions. The sample consists of 548 annual observations on 24 economies for labels 1981 to 2019. Of these economies, 16 experienced 64-knot winds. All except Australia, India and New Zealand normally report by calendar year.

\begin{table}[tbp]
\centering
\caption{Annual growth from the same quarterly GDP series under four year ends}
\label{tab:quarterly}
\footnotesize
\setlength{\tabcolsep}{6pt}
\begin{tabular}{lccccc}
\toprule
& Reporting & Calendar & & & Own-year effect \\
Lag $k$ & match & match & Implied & Difference & recorded here \\
\midrule
\multicolumn{6}{l}{\textit{Year to June}} \\
\quad $-$1 & 1.54 & 0.82 & 0.69 & $-$0.71 & $-$0.02 \\
 & (0.77) & (0.61) &  & (1.10) &  \\
\quad 0 & $-$1.23 & 1.63 & 1.69 & 2.86 & 0.03 \\
 & (0.48) & (0.73) &  & (0.80) &  \\
\quad 1 & 1.09 & $-$0.77 & $-$1.16 & $-$1.86 & 0.97 \\
 & (0.81) & (0.93) &  & (0.73) &  \\
\addlinespace
\multicolumn{6}{l}{\textit{Year to September}} \\
\quad $-$1 & 0.61 & 0.95 & 0.29 & 0.34 & 0.00 \\
 & (1.01) & (0.53) &  & (1.06) &  \\
\quad 0 & 1.59 & 0.59 & 1.29 & $-$1.00 & 0.60 \\
 & (0.68) & (0.99) &  & (0.51) &  \\
\quad 1 & $-$0.34 & 0.05 & 0.55 & 0.39 & 0.38 \\
 & (0.75) & (0.98) &  & (0.30) &  \\
\addlinespace
\multicolumn{6}{l}{\textit{Year to March}} \\
\quad $-$1 & 1.12 & 1.12 & 1.12 & 0.00 & 0.00 \\
 & (0.92) & (0.92) &  & (0.02) &  \\
\quad 0 & $-$0.65 & $-$0.69 & $-$0.66 & $-$0.03 & 1.00 \\
 & (0.89) & (0.87) &  & (0.02) &  \\
\quad 1 & 1.34 & 1.20 & 1.33 & $-$0.14 & 0.00 \\
 & (1.05) & (1.01) &  & (0.12) &  \\
\addlinespace
\multicolumn{6}{l}{\textit{Calendar year}} \\
\quad $-$1 & 1.48 & 1.48 & 1.48 & 0.00 & 0.00 \\
 & (0.55) & (0.55) &  &  &  \\
\quad 0 & $-$0.32 & $-$0.32 & $-$0.32 & 0.00 & 1.00 \\
 & (0.97) & (0.97) &  &  &  \\
\quad 1 & 0.72 & 0.72 & 0.72 & 0.00 & 0.00 \\
 & (0.88) & (0.88) &  &  &  \\
\bottomrule
\end{tabular}\space{}
\tablenotes{The 64-knot sample comprises 548 observations on 24 economies, 16 with exposure, for labels 1981--2019. All regressions include leads 1 and 2, lags 0 to 3, and economy and label-year effects. The table omits $k=-2$, 2 and 3. Parentheses give standard errors clustered by economy. ``Own-year effect recorded here'' gives the element of $\Gamma$ for a response at lag 0. The rotation ranks use 1,999 draws by basin on a cycle from 1977 to 2021.}
\end{table}

\subsection{A loss lasting one quarter}

We reduce GDP in each storm quarter by four log points times 64-knot exposure and restore its original level the next quarter. At full exposure the loss amounts to roughly one log point of annual output. We preserve each quarter's actual share of GDP and compare growth estimates with and without the imposed loss.

For years ending in June, the reporting-period match puts the loss in the storm year and the recovery in the next. The loss changes the coefficients at lags 0, 1 and 2 by $-0.98$, $+0.98$ and 0.00 log points. Calendar matching shifts both the loss and the recovery by almost a year, giving $-0.04$, $-0.93$ and $+0.91$. For March year ends, the storm-year estimates differ by less than 0.01 log points.

The projection in equation~\eqref{eq:gamma} predicts these shifts closely. Across all four year ends and all six coefficients, the calendar-year estimate for the imposed loss is within 0.02 log points of the value obtained by applying $\Gamma$ to the reporting-period estimates.

\subsection{Observed growth in the same quarters}

For years ending in June, changing the match reverses the signs of both the storm-year and the following year's estimates (Table~\ref{tab:quarterly} and Appendix Figure~\ref{fig:quarterly}). When we assign storms to the quarters included in GDP, growth is 1.23 points lower in the storm year and 1.09 points higher the next year. The calendar match shows growth 1.63 points higher in the storm year and 0.77 points lower the next year.

Storms between July and December account for 95 percent of exposure in these economies. The calendar regression places 97 percent of a storm-year response at lag 1. Its estimate at lag 0 largely reflects the coefficient for the year \emph{before} the storm, 1.54. Calendar matching can shift an association that predates the storm just as it can shift a loss.

The rotation rank for the storm-year coefficient under the correct match is 0.41. For the differences between matches, the ranks are 0.10 at lag 0 and 0.24 at lag 1. All three signs persist when we omit each of the 16 exposed economies in turn or extend the labels through 2024.

Even with dates aligned, the storm-year coefficient ranges from $-1.23$ for June years to 1.59 for September years. Changing the year end changes the number of months of post-storm output that enter the annual total.

For years ending in September, the calendar match places 60 percent of a storm-year response at lag 0 and 38 percent at lag 1. Few storms in this sample strike from January through March, so the March year end leaves the timing almost unchanged (Appendix Figure~\ref{fig:regroup}).

\subsection{Growth measured by quarter}

Using available quarters directly expands the sample to 34 economies. Relative to the quarter before the storm, GDP is 2.0 log points lower in the storm quarter and 3.8 log points lower in the next. One quarter later it is close to its earlier level (Figure~\ref{fig:quarterly}b). The respective rotation ranks are 0.10, 0.01 and 0.91. Relative to the average of the four preceding quarters, the first two declines are 0.9 and 2.7 log points, with ranks of 0.37 and 0.03. A brief loss can reduce one or two annual totals and affect up to three annual growth rates once the recovery is included.

\section{GDP reporting periods and five daily weather indices}
\label{sec:published}

Tropical cyclones have a local date of peak exposure. A heatwave or drought can last across two GDP years. We use the archive of \citet{nguyen2026archive} to examine exposure that accumulates day by day. We extended this exploratory comparison to all five indices after examining the storm estimates.

\subsection{Matching daily weather to the GDP year}

\citet{nguyen2026} estimate how storms, floods, droughts, heatwaves and cold spells affect growth in 196 economies over 1970--2023. Their storm index covers unusually strong gusts, including those outside tropical cyclones. The flood index uses at least seven consecutive days of unusually heavy rain as a proxy for flooding. The drought index records unusually dry days. Heatwaves and cold spells require at least three days of unusually high or low daily maximum temperatures. Each index rises with the intensity of exposure.

The authors average the daily indices by calendar year and use GDP growth from the Global Macro Database \citep{mueller2025}. We reproduce the regression in the impact column of their Appendix Table A1. It includes all five indices for the current year and the previous two years, lagged growth, and economy and year effects. Allowing for the lags leaves 10,161 observations over 1972--2023. Across the full sample and two groups of economies, all 48 coefficients and their standard errors agree with the archived tables to three decimal places.

We infer which observations in the Global Macro Database are likely to follow WDI fiscal years. First, the two growth series must differ by less than 0.05 log points in at least half of an economy's regression sample. We then adjust only observations with a gap below 0.5 log points and the same documented fiscal period as in the previous year. These criteria select 543 observations in 16 economies. Appendix~\ref{app:weather} examines alternative selection rules.

We identify spells in the daily series before dividing the days across years. For each selected observation we average exposure over the GDP reporting period and each of the two preceding years. Three reporting periods end in 2024, after the daily series ends, so we adjust only the lags in those cases. We keep the archived indices for all observations outside the selected group.

\subsection{The timing of a response confined to one GDP year}

\begin{figure}[tbp]
\centering
\includegraphics[width=\textwidth]{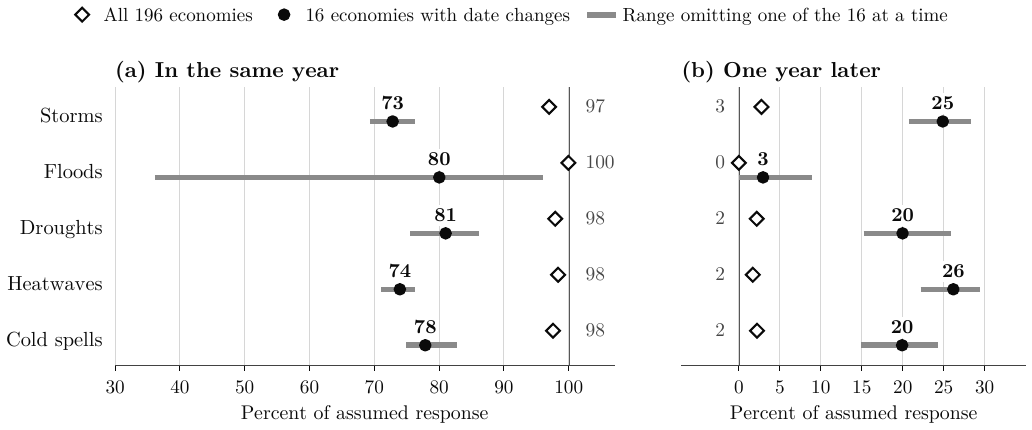}
\caption{Calendar-year weights on a response confined to one reporting year}
\label{fig:weather}
\fignotes{Each row assumes a unit response to that index alone in the current reporting period. Points give the corresponding weights from $\Gamma$ in percent. The horizontal lines show the range when we omit one economy at a time from the group of 16. The ranges describe sensitivity to sample composition. The panels have different horizontal scales. Weights can be negative and need not sum to 100. Table~\ref{tab:weatherlags} includes the second lag.}
\end{figure}

For each index, we calculate the weights on a response confined to the current reporting year. For heatwaves, we regress the reporting-year index on all fifteen calendar-year weather terms, lagged growth and the two sets of fixed effects. The coefficients show how much of a unit response to heatwaves each term would capture. Figure~\ref{fig:weather} gives the current and next-year weights for each index, holding lagged growth fixed.

For storms, the calendar match assigns 97 percent of this response to the same year in the global panel. In the 16 economies with date changes, it assigns 73 percent to the same year and 25 percent to the next. The smaller sample includes all 832 observations for those economies. For 289 of them we leave the dates unchanged.

For heatwaves, the same-year weight falls from 98 percent globally to 74 percent in the smaller sample. The next year picks up 26 percent for heatwaves and 20 percent each for droughts and cold spells. Omitting one economy at a time leaves the same-year heatwave weight between 71 and 76 percent. Fitting only the 543 selected observations puts 37 percent of the heatwave response at lag 1. This restriction changes both the reporting periods represented in the sample and the weight each observation carries.

A single year in Egypt has a large influence on the flood results. Just 12 of the 832 observations have positive calendar-year flood exposure. Egypt in 2019 alone accounts for 62 percent of the variation in that index after we remove the other regressors. The same-year weight is 80 percent with all 16 economies, 36 percent without Egypt and 96 percent without Myanmar. Egypt's flood index in 2019 is the largest in the sample. Its dates stay unchanged.

\subsection{Changes in estimated GDP growth responses}

Table~\ref{tab:weather} compares estimates from the original growth regression with estimates after we change the dates of all five indices together. Both regressions use the same observations and the original treatment of missing values.

\begin{table}[tbp]
\centering
\caption{GDP growth and current weather exposure under the two calendars}
\label{tab:weather}
\small
\setlength{\tabcolsep}{5pt}
\begin{tabular}{lcccccc}
\toprule
& \multicolumn{3}{c}{All 196 economies} & \multicolumn{3}{c}{16 economies with date changes} \\
\cmidrule(lr){2-4}\cmidrule(lr){5-7}
Index & Calendar & Reporting & Difference & Calendar & Reporting & Difference \\
\midrule
Storms & $-$3.663 & $-$3.468 & $-$0.195 & $-$6.912 & $-$6.169 & $-$0.743 \\
 & (1.959) & (1.982) & (0.318) & (7.194) & (7.260) & (3.181) \\
\addlinespace[2pt]
Floods & $-$0.343 & $-$0.342 & $-$0.002 & 5.795 & 5.866 & $-$0.071 \\
 & (0.275) & (0.276) & (0.003) & (2.201) & (2.635) & (1.671) \\
\addlinespace[2pt]
Droughts & $-$2.953 & $-$2.821 & $-$0.132 & $-$2.625 & $-$3.759 & 1.134 \\
 & (1.878) & (1.897) & (0.382) & (7.435) & (6.902) & (3.757) \\
\addlinespace[2pt]
Heatwaves & $-$1.138 & $-$1.277 & 0.139 & 0.347 & $-$1.019 & 1.366 \\
 & (0.752) & (0.750) & (0.075) & (2.017) & (2.188) & (0.820) \\
\addlinespace[2pt]
Cold spells & 0.170 & 0.364 & $-$0.195 & 3.979 & 5.811 & $-$1.832 \\
 & (1.107) & (1.116) & (0.105) & (2.436) & (2.525) & (0.951) \\
\bottomrule
\end{tabular}\space{}
\tablenotes{Coefficients give the change in growth in percentage points per unit of the annual index, conditional on the other weather terms, lagged growth, and economy and year effects. Units differ by index. Each column headed ``Difference'' gives calendar minus reporting, computed before rounding. Standard errors in parentheses are clustered by economy and paired for the difference. The panels use 10,161 and 832 observations. Table~\ref{tab:weathercheck} examines the treatment of missing growth and the sample restriction.}
\end{table}

The largest global change in a current coefficient is 0.18 of its calendar-year standard error, rising to 0.26 with the broader set of dates in Appendix~\ref{app:weather}. The 543 observations selected for a change of dates account for only 4 to 7 percent of the residual variation in the storm, drought, heatwave and cold-spell indices. For floods the share is below 0.1 percent.

The standard error of the difference can be much smaller than that of either estimate. The heatwave and cold-spell differences are 1.85 times their respective paired standard errors in absolute value.

The storm coefficient moves from $-3.66$ to $-3.47$ and the coefficient on the first lag from 6.14 to 6.27. The change in the current coefficient is about a tenth of its original standard error. The archive's treatment of missing growth matters more for the storm coefficient than the change of dates. Requiring observed growth in both the current and the previous year removes 248 observations in total. The calendar coefficient becomes $-2.97$ (Appendix~\ref{app:weather}).

The global flood estimates agree closely, yet both depend on a single observation. Omitting Mali in 1992 changes the calendar estimate from $-0.34$ to 0.41 and the reporting estimate from $-0.34$ to 0.42.

The timing adjustment matters more for some estimates in the 16 economies with date changes. For storms in this smaller sample, the impact coefficient moves from $-6.91$ to $-6.17$ and the coefficient at lag 1 from 10.86 to 8.51.

For heatwaves, the current-year coefficient changes sign, from 0.35 to $-1.02$. The difference is 1.37 with a paired standard error of 0.82. For cold spells the difference is $-1.83$ with a standard error of 0.95. Both differences keep their sign when we omit any one economy. The storm and drought differences change sign in some of these comparisons. The jackknife standard errors for heatwaves and cold spells are 0.91 and 1.08.

The change in the heatwave coefficient illustrates the role of unexplained growth. Applying $\Gamma$ to the fitted reporting-period coefficients gives an implied difference of $-0.14$. The observed difference of 1.37 has the opposite sign. The residual term in equation~\eqref{eq:actual} accounts for the reversal. With 16 clusters and several comparisons, the timing of the heatwave response remains uncertain.

\section{Using the reporting calendar}
\label{sec:practice}

The file \texttt{windows.csv} documents WDI reporting periods for 19 economies, 15 of which enter the cyclone sample. Each entry gives the source, the years covered and the dates of the reporting period. For a new release, researchers can compare published annual growth with growth calculated from four quarters of GDP under each plausible year end.

For 20 September 2017 the code returns 2018 for Puerto Rico and 2017 for the U.S. Virgin Islands. The date for a cyclone is the local peak in exposure. For heatwaves, identifying the whole spell before assigning days to GDP years preserves its duration even when the spell crosses a reporting boundary.

The column for lag 0 in equation~\eqref{eq:gamma} shows where an immediate response would appear. Repeating the calculation without each economy in turn identifies the most influential cases. Researchers can check those events against a second source, then fit both growth regressions to the same observations to measure the change in the estimates.

Over lags 0 to 3, the calendar match recovers more than 99 percent of a storm-year response in the full panel and 91 percent for fiscal observations with separate slopes. The observed gap is larger for this sum than for lag 0. Distinguishing an immediate loss late in the year from a delayed loss requires data within the year or a model of how the time left in the year affects annual output.

\section{Conclusion}

The size of the timing error depends in part on when the storm season falls relative to the end of the GDP year. In our quarterly exercise, most exposure occurs between July and December. For years ending in June, calendar matching places almost the entire imposed loss a year late. For years ending in March, the two matches give nearly identical estimates.

Across 92 economies, the estimated growth response to cyclones changes little in the storm year. The gap widens over four years. Among fiscal reporters the estimates depend heavily on the year covering Irma and Maria, leaving the timing of actual losses uncertain. In the five-index comparison, the global estimates change little relative to their original standard errors when we adjust the dates for a small share of observations.

The reporting calendar identifies the GDP observation that covers each event. Researchers can then use the exposure histories to measure how much of an apparent delay the dates alone could produce, before they draw conclusions about the speed of the economic response.

\section*{Data and code availability}
\begingroup\setstretch{1.12}\raggedright
The reporting calendar, data and replication code are available at
\mbox{\url{https://github.com/williamguey/gdp-reporting-calendars}}.\par\endgroup

\begingroup
\singlespacing
\small
\raggedright
\interlinepenalty=10000
\setlength{\bibsep}{0.22\baselineskip}

\endgroup

\clearpage
\setlength{\intextsep}{5pt}\setlength{\floatsep}{7pt}\setlength{\textfloatsep}{10pt}\setstretch{1.00}
\appendix
\setcounter{table}{0}
\setcounter{figure}{0}
\renewcommand{\thetable}{A\arabic{table}}
\renewcommand{\thefigure}{A\arabic{figure}}
\def\theHtable{A\arabic{table}}
\def\theHfigure{A\arabic{figure}}

\section{Sources and evidence for the reporting periods}
\label{app:calendar}

\begin{figure}[!htbp]
\centering
\includegraphics[width=\textwidth]{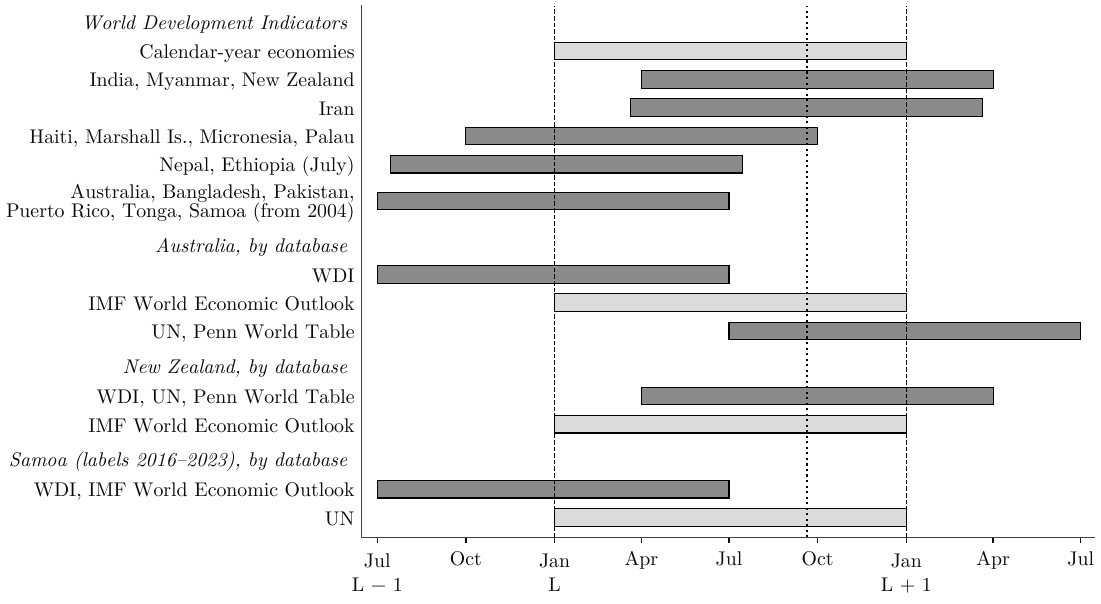}
\caption{Months covered by GDP labelled $L$}
\label{fig:windows}
\fignotes{Bars cover twelve months. Light bars denote calendar years. The dashed lines bound calendar year $L$. The dotted line marks 20 September, the date of peak exposure to Maria in Puerto Rico in 2017. The upper block gives December 2026 WDI periods. The lower blocks compare databases. Nepal is shown for reference and has no storm exposure in our data.}
\end{figure}

Table~\ref{tab:sources} lists the sources for the reporting calendar. Figure~\ref{fig:windows} shows the months each period covers. For the 28 economies where we use the WDI default, the UN \emph{Fiscal Year Notes} (January 2026) indicate calendar years. We can compare 769 of 847 observations. The two databases can draw on the same sources.

National tables in the UN's \emph{Main Aggregates and Detailed Tables} (2025) identify calendar years for 23 economies, including the six most exposed. Growth matches WDI within 0.01 percentage points for Bermuda (2016 and 2019), Vanuatu (2015), Fiji (2016) and Macao (2017). Fiji's 2019 figures differ by 8.16 points. For Antigua and Barbuda and St Kitts and Nevis, national releases match 2017 WDI growth to two decimals. The earlier St Kitts and Nevis submission ends in 2016, so we assume continuity.

The U.S. Bureau of Economic Analysis converts fiscal data to calendar years for American Samoa, Guam, the Northern Mariana Islands and the U.S. Virgin Islands (\emph{Summary of Methodologies}, 2022, p.~20). Its Virgin Islands series (June 2024, Table~1.2) reproduces WDI growth for 2013--2022, including the year of Maria.

Of 89 economies with at least eight comparable years of quarterly data, 79 fit the calendar year best. Four of the other ten are fiscal reporters (Australia, India, New Zealand and Samoa). For the remaining six, none of the windows closely reproduces annual growth. Four of these six enter the cyclone sample (El Salvador, Russia, Sri Lanka and Thailand). The other two are Belarus and Rwanda. Of the 79 economies for which calendar years fit best, 25 enter our sample. Their quarterly comparisons cover 468 observations accounting for 14 percent of calendar reporters' 64-knot exposure. Older WDI volumes list June year ends for three of the 77 economies (Mauritius, Eswatini and Tanzania).

We compare growth rates in national publications and archived WDI releases, taking the best fit for each possible label. At the documented label, the RMSE against archived WDI releases is at most 0.03 for Haiti, the Marshall Islands, Micronesia, Myanmar and Puerto Rico. For Tonga it is 1.10, compared with 2.07 one label earlier and 2.89 one label later.

\emph{Australia.} Summing quarterly GDP over years ending in June reproduces WDI growth for labels 1962--2024. The 1998 edition lists calendar years, although June years fit the April 1998 WDI release better. The other 17 editions support June years.

\emph{New Zealand.} The output measure of quarterly GDP reproduces WDI growth for labels 1990--2024 when summed from April to March. The editions of 1999, 2001--2004 and 2006--2015 give a 31 March year end. The 1998, 2016 and 2017 editions give calendar years.

\emph{Pakistan.} The IMF numbers quarters from the start of Pakistan's fiscal year. After converting the quarter numbers to calendar dates, we reproduce WDI growth for labels 2018--2024 with an RMSE of 0.05 for years ending in June, compared with 1.03 for calendar years. All 18 editions agree.

\emph{Samoa.} Years ending in June reproduce WDI growth from quarterly GDP for labels 2016--2023. Through 1999, WDI growth matches or nearly matches the UN calendar-year series. A 1996 World Bank report gives December as the end of the fiscal year before 1991.

\emph{India.} Of the periods we construct from quarterly GDP, April--March gives the closest fit. All 18 editions agree.

\emph{Haiti.} The statistical institute publishes growth for fiscal years ending in September (IHSI, \emph{Comptes \'economiques en 2020}). All 18 editions agree.

\emph{Marshall Islands, Micronesia and Palau.} Economic reviews prepared for the three governments give national accounts for years ending in September. The series begin in 2005 for the Marshall Islands, 1996 for Micronesia and 2001 for Palau.

\emph{Myanmar.} The June 2024 \emph{Myanmar Economic Monitor} (p.~11) reports April--March growth, which fits WDI labels 2019--2023 with an RMSE of 0.04. The 1980 \emph{World Tables} and all 18 editions give the same period. Myanmar shifted to an October--September fiscal year in 2018/19 (IMF Country Report 20/88). The 2018 label remains uncertain. Omitting Myanmar changes the pooled storm-year gap by less than 0.01 log points.

\emph{Puerto Rico.} The Planning Board prepares accounts for July through June (U.S.\ Government Accountability Office, GAO-06-541, p.~33). Its growth rates for fiscal years 1991 to 2016 (GAO-18-387, p.~61) agree with WDI growth at the same label to within 0.01 points in 20 of the 26 years. For 1991--2003 the RMSE is 0.00, compared with 2.59 and 3.24 at the adjacent labels. Nominal GDP for the fiscal year in a report by the UN Economic Commission for Latin America and the Caribbean (LC/MEX/L.646, Table 19) matches the WDI figure at the same label in 1985, 1990, 1995 and 2000. The editions of 1998, 1999, 2001 and 2002 list calendar years. The other 14 give a June year end. A separate attempt to date the series using monthly payroll employment was inconclusive.

The current WDI growth rate differs from the UN series and from WDI releases through 2013 at every label up to 1990. The gaps reach 3.2 points before 1990 and 6.6 points in 1990. A second discrepancy occurs in 2004, when WDI growth is 8.7 percent and the Planning Board reports 3.0 percent. Lower WDI growth over the next three labels brings the series back to the official level. The adjusted series in Table~\ref{tab:sensitivity} uses UN growth through 1990, Planning Board growth from 1991 to 2015 and WDI growth thereafter.

\emph{Tonga.} The Reserve Bank's 2018--19 report and a 1989 World Bank report give June year ends. The Tonga Statistics Department's \emph{GDP Table 2024--25}, Table~3, gives volumes at 2016/17 prices. Growth matches the WDI to within 0.01 points for 2016--2025. This series starts after cyclones Cora and Waka.

\emph{Bangladesh, Ethiopia and Iran.} The printed editions agree with current metadata apart from the calendar-year entry for Ethiopia in 1998. Growth in the April 1998 WDI release closely tracks current growth at the same label (correlation 0.97), indicating that the change in documentation left the dates of the series intact. For Bangladesh the World Bank's spring 2021 \emph{South Asia Economic Focus} confirms the period.

\emph{Mauritius, Eswatini and Tanzania.} We classify all three as calendar-year reporters. Some editions list June year ends, including 2004 and 2006--2009 for Mauritius, 2003 and 2004 for Eswatini, and 1998 and 2001 for Tanzania.

For Mauritius, the earlier documentation describes the data available at the time. In the 13 WDI releases from April 2003 to October 2009, growth closely tracks the average of two adjacent calendar years. The median RMSE is 0.46, compared with 1.65 for the calendar year. The statistical office compiles calendar-year accounts (\emph{National Accounts of Mauritius 2010}, p.~12). For 1980--2019, current WDI growth matches UN growth with an RMSE of 0.32 at the same label, compared with 4.04 and 4.37 at the adjacent labels.

\begin{table}[htbp]
\centering
\caption{Data sources}
\label{tab:sources}
\footnotesize
\setlength{\tabcolsep}{4pt}
\begin{tabular}{>{\raggedright\arraybackslash}p{0.38\textwidth}>{\raggedright\arraybackslash}p{0.55\textwidth}}
\toprule
Source & Identifier or address \\
\midrule
World Development Indicators, December 2026 & \url{https://doi.org/10.57966/6rwy-0b07} \\
WDI archived releases, 1989--2026 & \url{https://datatopics.worldbank.org/world-development-indicators/wdi-archives.html} \\
WDI printed editions, 1998--2017 & World Bank Open Knowledge Repository (individual volume addresses in the manifest) \\
Publications cited in this appendix & One address per document in the manifest \\
Quarterly national accounts and World Economic Outlook, IMF & \url{https://api.imf.org/external/sdmx/2.1/} \\
Quarterly national accounts for New Zealand, OECD & \url{https://api.db.nomics.world/v22/series/OECD/DSD_NAMAIN1@DF_QNA} (DBnomics) \\
National Accounts Main Aggregates, UN & \url{https://unstats.un.org/unsd/amaapi/api/file/6} \\
Penn World Table 11.0 & \url{https://doi.org/10.34894/FABVLR} \\
IBTrACS version 4r01 & \url{https://doi.org/10.25921/82ty-9e16} \\
TCE-DAT, country events & \url{https://doi.org/10.5880/PIK.2017.005} \\
TCE-DAT, population grid & \url{https://doi.org/10.5880/PIK.2017.008} \\
GeoNames populated places & \url{https://download.geonames.org/export/dump/} \\
Replication archive of \citet{nguyen2026} & \url{https://doi.org/10.5281/zenodo.20675989} \\
\bottomrule
\end{tabular}
\tablenotes{We retrieved the files in December 2026. The replication manifest gives the full address, retrieval time, file size and SHA-256 checksum for each file.}
\end{table}

\section{Measuring exposure to wind}
\label{app:wind}

\emph{Storm tracks.} We use the main IBTrACS tracks. US agencies report one-minute maximum wind speeds for 87 percent of track points. Elsewhere we use reports from other agencies and divide ten-minute speeds by 0.88. We interpolate gaps of up to twelve hours. US agencies report the radius of maximum wind for most points since 2001 and almost none earlier. To fill the gaps, we regress the logarithm of the radius on wind speed and latitude using 78,138 track points from 2001 onwards ($R^2=0.42$).

\emph{Wind field.} We interpolate storm positions at half-hour intervals. At distance $\rho$ from the centre, the rotating wind speed is
\begin{equation}
v(\rho)=\left(V-V_T\right)\sqrt{\left(R/\rho\right)^{B}\exp\left[1-\left(R/\rho\right)^{B}\right]},
\label{eq:holland}
\end{equation}
where $V$ is the maximum wind speed, $V_T$ is translation speed and $R$ is the radius of maximum wind. The shape parameter $B$ in \citet{holland2008} depends on the pressure deficit, its rate of change, latitude and translation speed. We restrict $B$ to the interval from 1 to 2.5 and add the translation vector with weight $\min(1,R/\rho)$. We consider locations within five degrees of the centre and set winds below 34 knots to zero. We omit track points after the storm becomes extratropical because the profile no longer applies.

\emph{Population.} Each location receives a fixed weight equal to its share of the economy's 2015 population. The TCE-DAT grid covers places where its model estimates winds of at least 34 knots between 1950 and 2015. It misses places first hit after 2015. We use GeoNames populated places for the 18 sample economies outside TCE-DAT.

\emph{Dates.} We assign each economy--storm pair to the day when $\sum_j w_j V_{jt}^3$ reaches its maximum. Here $w_j$ is the weight of location $j$ and $V_{jt}$ is wind speed there at time $t$. We convert to local solar time by adding one hour for every 15 degrees of longitude east.

\emph{Exposure measures.} Let $V_j$ be the highest wind speed at location $j$ during the storm. We calculate 64-knot exposure as $\sum_j w_j\,1[V_j\geq 64\text{ kt}]$ and use the same expression with thresholds of 34 or 96 knots for the other measures. The damage index is
\begin{equation}
D=\sum_j w_j\,\frac{v_j^3}{1+v_j^3},
\qquad
v_j=\frac{\max\left(V_j-25.7,\,0\right)}{74.7-25.7},
\end{equation}
where wind speeds are in metres per second \citep{emanuel2011, eberenz2021}.

\emph{Comparison with TCE-DAT.} TCE-DAT uses earlier tracks and derives wind speed and missing values of the radius of maximum wind from central pressure. Our model gives lower average exposure (Table~\ref{tab:validation}).

We match storms by economy and track identifier or, where necessary, by economy and a difference of at most five days between storm formation dates. This procedure links 99.5 percent of TCE-DAT exposure in the sample economies. Among matched events over 1980--2015, our field moves 6.8 percent of exposure overall and 57.6 percent among fiscal reporters. TCE-DAT gives 4.4 and 43.6 percent. For growth labels through 2013, allowing two leads, the fiscal next-year weights are 84 and 72 percent respectively, falling to 72 and 51 percent without Puerto Rico.

\begin{table}[htbp]
\centering
\caption{Exposure estimates from our wind field and TCE-DAT}
\label{tab:validation}
\footnotesize
\setlength{\tabcolsep}{5pt}
\begin{tabular}{lcccccc}
\toprule
& \multicolumn{4}{c}{Correlation with TCE-DAT} & \multicolumn{2}{c}{Mean, matched events} \\ \cmidrule(lr){2-5}\cmidrule(lr){6-7}
Index & matched & matched, rank & all events & economy-year & TCE-DAT & this paper \\
\midrule
64-knot exposure & 0.77 & 0.44 & 0.74 & 0.73 & 0.048 & 0.028 \\
Damage index & 0.79 & 0.63 & 0.75 & 0.74 & 0.003 & 0.001 \\
34-knot exposure & 0.86 & 0.69 & 0.71 & 0.77 & 0.195 & 0.178 \\
96-knot exposure & 0.67 & 0.38 & 0.64 & 0.63 & 0.009 & 0.004 \\
\bottomrule
\end{tabular}\space{}
\tablenotes{The comparison covers 1980--2015. ``Matched'' uses the 2,300 economy--storm pairs common to both sources. ``All events'' includes pairs present in one source only and assigns zero to the other. ``Economy-year'' sums exposure by calendar year. Rank correlations use pairs with values above 0.01 in at least one source, or above 0.0001 for the damage index.}
\end{table}

\clearpage
\renewcommand{\arraystretch}{0.90}
\section{Alternative exposure measures and sensitivity checks}
\label{app:other}

Tables~\ref{tab:main_D} and~\ref{tab:main_P34} use alternative exposure measures. At lag 0 the coefficients are $-17.9$ and $-18.0$ for the damage index and $-0.59$ and $-0.61$ for 34-knot exposure. In each pair the reporting estimate comes first. Table~\ref{tab:sensitivity} varies the specification. We added the four variants marked in the table after seeing the first estimates. We also added the subsamples in Table~\ref{tab:transfer}, the quarterly sensitivity checks, the coverage checks and New Zealand, whose reporting period we established later. New Zealand has no 64-knot exposure.

Under reporting dates, the damage index has large coefficients two years and one year before the storm, 13.7 and 15.9 (rotation ranks 0.06 and 0.04). Dropping the five largest exposures changes the storm-year coefficient on the index from $-17.9$ to $-3.6$. The replication package includes every variant for all measures, including exposure to 96-knot winds.

\emph{Evidence for the calendar.} Excluding the 28 economies classified by default changes both the calendar evidence and the sample. The pooled storm-year gap rises to 0.14 (standard error 0.31). Keeping only the 25 calendar reporters with quarterly support and the 15 fiscal reporters raises it to 0.20 (0.39). The weight on a hypothetical immediate response at lag 1 rises from 8 to 28 percent in this last comparison.

\emph{Puerto Rico in 2018.} For fiscal reporters, omitting this observation changes both the storm-year and next-year gaps (Section~\ref{sec:estimates}). The jackknife standard errors are 0.71 and 1.36 with published growth and 0.79 and 1.39 with adjusted growth.

\begin{table}[htbp]
\centering
\caption{Growth and the damage index under the two matches}
\label{tab:main_D}
\footnotesize
\setlength{\tabcolsep}{4pt}
\begin{tabular}{lcccccccc}
\toprule
& \multicolumn{4}{c}{All economies} & \multicolumn{4}{c}{Fiscal reporters} \\ \cmidrule(lr){2-5}\cmidrule(lr){6-9}
Lag $k$ & Reporting & Calendar & Implied & Difference & Reporting & Calendar & Implied & Difference \\
\midrule
$-2$ & 13.7 & 13.7 & 13.0 & 0.1 & 5.1 & 5.8 & 0.0 & 0.7 \\
 & (11.9) & (12.0) &  & (0.2) & (11.4) & (12.8) &  & (2.3) \\
 & [0.06] &  &  & [0.95] & [0.68] &  &  & [0.93] \\
$-1$ & 15.9 & 16.4 & 15.8 & 0.5 & $-$10.7 & $-$0.6 & 2.7 & 10.1 \\
 & (9.1) & (9.0) &  & (0.4) & (5.7) & (5.5) &  & (4.5) \\
 & [0.04] &  &  & [0.56] & [0.39] &  &  & [0.32] \\
0 & $-$17.9 & $-$18.0 & $-$16.3 & $-$0.1 & $-$15.6 & $-$13.9 & $-$11.9 & 1.7 \\
 & (3.8) & (3.9) &  & (0.2) & (5.2) & (4.9) &  & (4.2) \\
 & [0.03] &  &  & [0.85] & [0.22] &  &  & [0.85] \\
1 & 1.0 & $-$0.2 & 0.1 & $-$1.2 & 8.9 & $-$10.6 & $-$11.1 & $-$19.5 \\
 & (4.5) & (4.5) &  & (1.2) & (3.9) & (9.4) &  & (7.1) \\
 & [0.88] &  &  & [0.22] & [0.47] &  &  & [0.16] \\
2 & 14.7 & 13.7 & 13.9 & $-$0.9 & 24.4 & 4.5 & 10.6 & $-$19.9 \\
 & (4.1) & (4.1) &  & (1.0) & (28.5) & (2.7) &  & (27.7) \\
 & [0.05] &  &  & [0.34] & [0.06] &  &  & [0.16] \\
3 & $-$2.2 & $-$1.6 & $-$1.9 & 0.6 & 46.5 & 56.1 & 34.9 & 9.6 \\
 & (7.3) & (7.4) &  & (1.2) & (18.2) & (14.1) &  & (23.1) \\
 & [0.72] &  &  & [0.47] & [0.01] &  &  & [0.33] \\
\addlinespace
Sum, 0 to 3 & $-$4.4 & $-$6.1 & $-$4.3 & $-$1.7 & 64.3 & 36.0 & 22.5 & $-$28.2 \\
 & (9.5) & (9.5) &  & (1.3) & (24.3) & (16.0) &  & (21.3) \\
 & [0.82] &  &  & [0.24] & [0.06] &  &  & [0.12] \\
\bottomrule
\end{tabular}\space{}
\tablenotes{The specification follows Table~\ref{tab:main} with the damage index as the exposure measure. A value of one represents complete damage at every location. The highest value for a single storm in the sample is 0.48. Parentheses give conventional clustered errors, brackets give no-effect rotation ranks and the implied estimates use $\Gamma$.}
\end{table}

\clearpage
\begin{table}[!p]
\centering
\caption{Growth and exposure to 34-knot winds under the two matches}
\label{tab:main_P34}
\footnotesize
\setlength{\tabcolsep}{4pt}
\begin{tabular}{lcccccccc}
\toprule
& \multicolumn{4}{c}{All economies} & \multicolumn{4}{c}{Fiscal reporters} \\ \cmidrule(lr){2-5}\cmidrule(lr){6-9}
Lag $k$ & Reporting & Calendar & Implied & Difference & Reporting & Calendar & Implied & Difference \\
\midrule
$-2$ & 0.14 & 0.11 & 0.13 & $-$0.03 & 0.73 & 0.49 & 0.38 & $-$0.24 \\
 & (0.25) & (0.25) &  & (0.02) & (0.23) & (0.37) &  & (0.25) \\
 & [0.51] &  &  & [0.37] & [0.07] &  &  & [0.50] \\
$-1$ & 0.12 & 0.16 & 0.13 & 0.04 & 0.12 & 0.37 & 0.48 & 0.24 \\
 & (0.22) & (0.22) &  & (0.03) & (0.19) & (0.28) &  & (0.20) \\
 & [0.56] &  &  & [0.26] & [0.76] &  &  & [0.47] \\
0 & $-$0.59 & $-$0.61 & $-$0.57 & $-$0.02 & 0.45 & 0.42 & 0.27 & $-$0.03 \\
 & (0.21) & (0.21) &  & (0.04) & (0.41) & (0.25) &  & (0.41) \\
 & [0.01] &  &  & [0.54] & [0.28] &  &  & [0.94] \\
1 & 0.19 & 0.13 & 0.16 & $-$0.05 & 1.32 & 0.69 & 0.96 & $-$0.63 \\
 & (0.30) & (0.31) &  & (0.05) & (0.36) & (0.74) &  & (0.54) \\
 & [0.40] &  &  & [0.12] & [$<$0.01] &  &  & [0.07] \\
2 & $-$0.01 & 0.05 & 0.00 & 0.05 & 0.09 & 0.69 & 0.66 & 0.60 \\
 & (0.23) & (0.23) &  & (0.04) & (0.60) & (0.62) &  & (0.20) \\
 & [0.97] &  &  & [0.10] & [0.84] &  &  & [0.10] \\
3 & $-$0.41 & $-$0.43 & $-$0.39 & $-$0.02 & 0.72 & 0.46 & 0.46 & $-$0.25 \\
 & (0.25) & (0.25) &  & (0.05) & (0.34) & (0.27) &  & (0.37) \\
 & [0.07] &  &  & [0.49] & [0.08] &  &  & [0.47] \\
\addlinespace
Sum, 0 to 3 & $-$0.82 & $-$0.86 & $-$0.81 & $-$0.04 & 2.57 & 2.26 & 2.34 & $-$0.31 \\
 & (0.55) & (0.54) &  & (0.04) & (0.84) & (0.80) &  & (0.39) \\
 & [0.18] &  &  & [0.31] & [$<$0.01] &  &  & [0.51] \\
\bottomrule
\end{tabular}\space{}
\tablenotes{The specification follows Table~\ref{tab:main}. Exposure is the share of the population experiencing winds of at least 34 knots. Notation follows Table~\ref{tab:main_D}.}
\end{table}

\begin{table}[!p]
\centering
\caption{Sensitivity of the estimated growth response to 64-knot winds}
\label{tab:sensitivity}
\scriptsize
\setlength{\tabcolsep}{3pt}
\resizebox{\linewidth}{!}{\begin{tabular}{lcccccccc}
\toprule
& \multicolumn{4}{c}{All economies} & \multicolumn{4}{c}{Fiscal reporters} \\ \cmidrule(lr){2-5}\cmidrule(lr){6-9}
& \multicolumn{2}{c}{Reporting match} & \multicolumn{2}{c}{Difference} & \multicolumn{2}{c}{Reporting match} & \multicolumn{2}{c}{Difference} \\
Variant & lag 0 & lag 1 & lag 0 & lag 1 & lag 0 & lag 1 & lag 0 & lag 1 \\
\midrule
Baseline, labels 1980--2019 & $-$1.35 & 0.89 & 0.01 (0.09) & $-$0.20 (0.19) & $-$0.56 & 1.93 & 0.27 (0.89) & $-$1.85 (1.05) \\
One lead, lags 0--2 & $-$1.48 & 0.97 & 0.01 (0.10) & $-$0.20 (0.19) & $-$0.67 & 1.80 & 0.26 (0.88) & $-$1.88 (1.07) \\
Two leads, lags 0--5 & $-$1.36 & 0.91 & 0.02 (0.09) & $-$0.21 (0.19) & $-$0.45 & 2.01 & 0.37 (0.77) & $-$1.83 (1.22) \\
Per capita growth & $-$1.48 & 0.65 & $-$0.02 (0.07) & $-$0.10 (0.10) & $-$0.28 & 1.41 & 0.00 (0.76) & $-$0.95 (0.67) \\
Growth winsorized & $-$1.34 & 0.81 & 0.04 (0.11) & $-$0.22 (0.19) & $-$0.69 & 1.93 & 0.51 (0.93) & $-$2.00 (0.99) \\
Labels 1980--2024 & $-$0.20 & 0.72 & 0.01 (0.08) & $-$0.19 (0.18) & $-$0.60 & 1.95 & 0.39 (0.89) & $-$1.92 (1.12) \\
The same, no 2020--2022$^{a}$ & $-$0.47 & 0.75 & 0.02 (0.09) & $-$0.21 (0.19) & $-$0.69 & 1.87 & 0.31 (0.89) & $-$1.95 (1.09) \\
Labels 1990--2019 & $-$0.81 & 1.07 & $-$0.03 (0.08) & $-$0.23 (0.21) & $-$0.29 & 2.11 & $-$0.07 (0.79) & $-$2.00 (1.07) \\
Period-overlap year effects & $-$1.36 & 0.90 & 0.02 (0.10) & $-$0.22 (0.20) & $-$0.45 & 1.96 & 0.19 (1.02) & $-$1.97 (1.03) \\
Region-by-year effects & $-$1.21 & 1.00 & 0.00 (0.09) & $-$0.17 (0.19) & $-$0.50 & 1.60 & 0.23 (0.84) & $-$1.62 (1.23) \\
Year effects by group & $-$1.40 & 0.86 & 0.06 (0.10) & $-$0.21 (0.19) & $-$1.29 & 1.08 & 0.67 (0.87) & $-$2.06 (1.03) \\
Economy-specific trends$^{a}$ & $-$1.13 & 1.07 & 0.01 (0.09) & $-$0.22 (0.20) & $-$0.15 & 2.39 & 0.20 (0.89) & $-$1.96 (1.06) \\
Without Puerto Rico 2004 & $-$1.33 & 0.90 & 0.01 (0.09) & $-$0.20 (0.18) & $-$0.45 & 2.03 & 0.27 (0.89) & $-$1.85 (1.05) \\
Puerto Rico series corrected$^{a}$ & $-$1.29 & 0.87 & $-$0.05 (0.06) & $-$0.14 (0.12) & $-$0.09 & 1.76 & $-$0.32 (0.70) & $-$1.28 (0.80) \\
UN growth rates$^{a}$ & $-$1.66 & 0.70 & $-$0.04 (0.06) & $-$0.14 (0.12) & $-$0.02 & 2.34 & $-$0.22 (0.74) & $-$1.36 (0.74) \\
Without five largest exposures & $-$0.95 & 0.86 & $-$0.09 (0.08) & $-$0.04 (0.05) & 0.91 & 1.90 & $-$1.24 (0.55) & $-$0.06 (0.75) \\
\addlinespace
One economy out, minimum & $-$1.54 & 0.73 & $-$0.06 & $-$0.22 & $-$1.56 & 1.54 & $-$1.69 & $-$2.91 \\
One economy out, maximum & $-$1.24 & 1.00 & 0.06 & $-$0.02 & 1.65 & 3.07 & 0.79 & $-$0.29 \\
\bottomrule
\end{tabular}\space{}}
\tablenotes{The table reports estimates at lags 0 and 1 for the reporting-period match and the difference between matches (calendar minus reporting). Parentheses give standard errors for the differences, clustered by economy. The winsorized series limits growth to the range between the 1st and 99th percentiles. Appendix~\ref{app:calendar} describes the corrected Puerto Rico series. We substitute UN growth for WDI growth in the 3,107 observations for which both cover the same months. Period-overlap effects weight calendar years by the months each observation covers. Group-specific year effects allow separate year effects for fiscal reporters. The last two rows give ranges from 22 regressions. We omit one economy at a time, covering the 15 fiscal reporters and any other economy among the eight with the largest sum of squared exposure. $^{a}$ Added after we saw the first estimates.}
\end{table}

\clearpage
\renewcommand{\arraystretch}{0.93}
\setstretch{1.02}
\section{Storms assigned to a different GDP year}
\label{app:moved}

The 13 largest reassigned events account for 99 percent of moved exposure (Table~\ref{tab:moved}). National releases give real GDP growth for the same fiscal year for 12 of these events. For Hurricane Hugo, the nominal levels agree but real growth differs (Section~\ref{sec:data}). The Samoa Bureau of Statistics' December 2021 accounts reproduce WDI growth for 2011--2019, including Evan. In Bangladesh, Palau and Tonga, published growth fits the end-year label better than either neighbour over the available years. Individual years can differ. Tonga reports 1.6 percent for Waka's year against 4.4 in the WDI. The file \texttt{storm\_benchmarks.csv} gives the comparisons.

\begin{figure}[!htbp]
\centering
\includegraphics[width=0.75\textwidth]{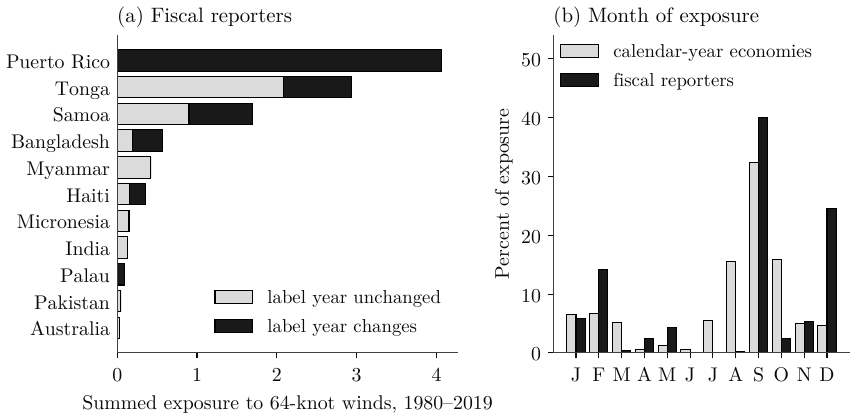}
\caption{Exposure to 64-knot winds by economy and month}
\label{fig:distributions}
\fignotes{Panel (a) sums the share of residents exposed across storms in 1980--2019. One unit represents exposure of the full population to one storm. Fiscal reporters with negligible or zero exposure are omitted. Panel (b) gives each month's share of total exposure within each group.}
\end{figure}

\begin{figure}[!p]
\centering
\includegraphics[width=0.905\textwidth]{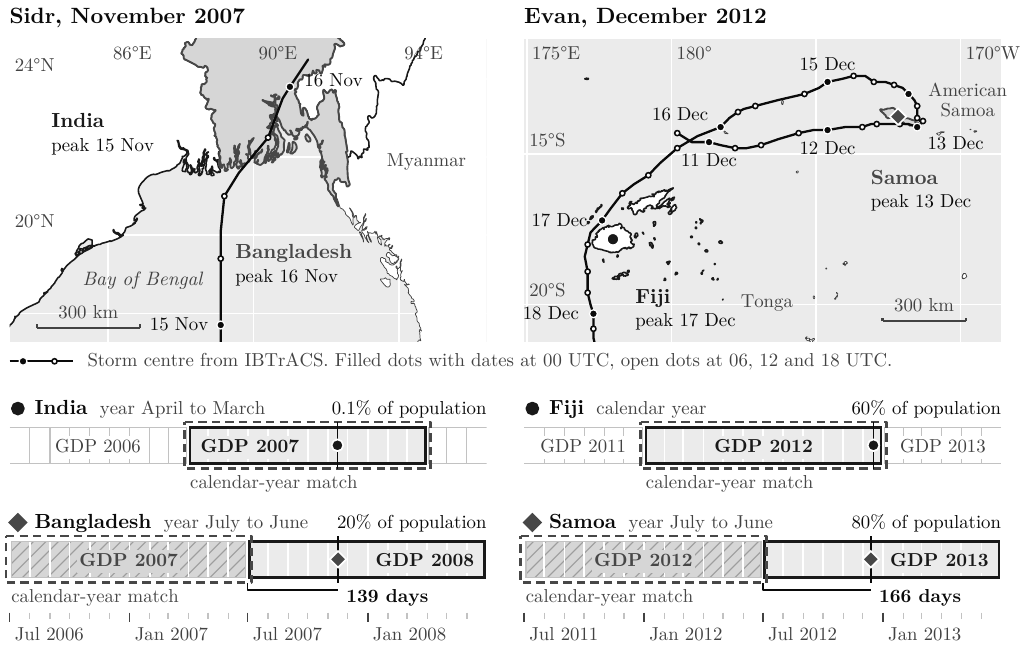}
\caption{Reporting periods for Cyclone Sidr and Cyclone Evan}
\label{fig:examples}
\fignotes{Solid outlines mark the period of peak exposure and dashed outlines the calendar match. Day counts run from the close of the calendar-matched period to the local peak. Percentages give 64-knot exposure. Tracks are from IBTrACS and coastlines from Natural Earth.}
\par\vspace{9pt}

\includegraphics[width=0.905\textwidth]{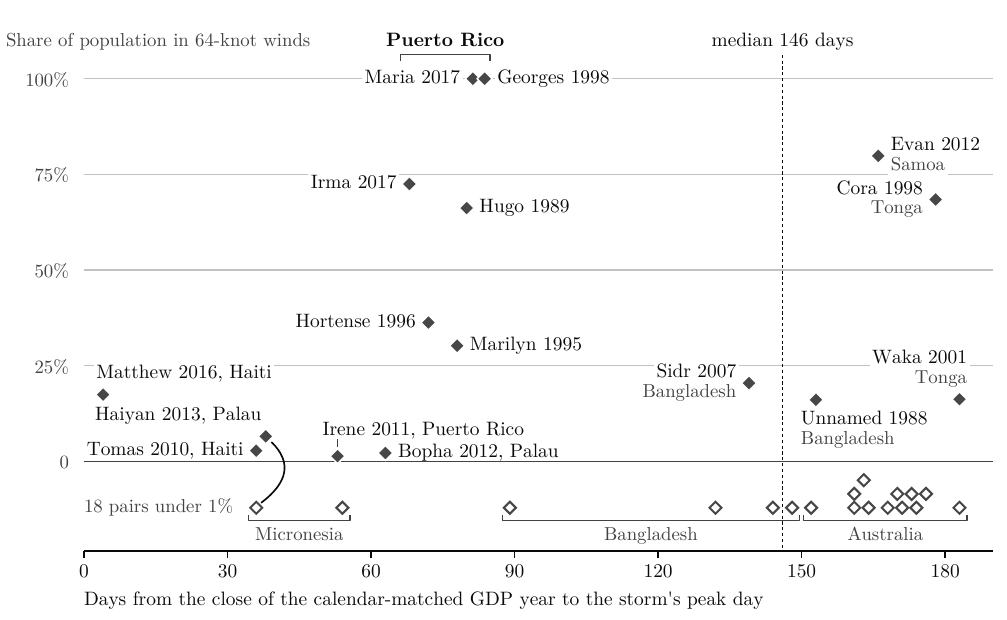}
\caption{Days between the end of the calendar-matched GDP year and peak exposure}
\label{fig:days}
\setstretch{1.10}
\fignotes{There are 34 pairs and 33 storms. The curve links the two observations for Haiyan. Open diamonds show exposures below one percent on a separate row. We separate overlapping markers slightly. The vertical line marks the median.}
\end{figure}

Moving the six labels in those four economies back one year cuts the fiscal next-year weight from 76 to 61 percent and from 43 to 1 percent without Puerto Rico. Figures~\ref{fig:distributions}, \ref{fig:examples} and \ref{fig:days} show the events and dates.

\begin{table}[htbp]
\centering
\caption{Growth around large storms whose GDP label differs from the calendar year}
\label{tab:moved}
\footnotesize
\setlength{\tabcolsep}{3.5pt}
\begin{tabular}{llrccccccc}
\toprule
& & Local & GDP & Days since & Share of & 64-knot & \multicolumn{3}{c}{GDP growth, \%, in label} \\ \cmidrule(lr){8-10}
Economy & Storm & date & label & close & year left & exposure & storm year & GDP label & next \\
\midrule
Puerto Rico & Maria & 20 Sep 2017 & 2018 & 82 & 0.78 & 1.00 & $-$2.9 & $-$4.4 & 1.7 \\
Puerto Rico & Georges & 21 Sep 1998 & 1999 & 83 & 0.78 & 1.00 & 5.5 & 5.4 & 3.3 \\
Samoa & Evan & 13 Dec 2012 & 2013 & 166 & 0.55 & 0.80 & $-$3.7 & 0.1 & 0.7 \\
Puerto Rico & Irma & 6 Sep 2017 & 2018 & 68 & 0.82 & 0.72 & $-$2.9 & $-$4.4 & 1.7 \\
Tonga & Cora & 25 Dec 1998 & 1999 & 178 & 0.52 & 0.68 & 2.3 & 2.3 & 3.8 \\
Puerto Rico & Hugo & 18 Sep 1989 & 1990 & 80 & 0.78 & 0.66 & 4.3 & $-$2.8$^{a}$ & 2.3 \\
Puerto Rico & Hortense & 10 Sep 1996 & 1997 & 72 & 0.81 & 0.36 & 2.3 & 4.9 & 5.5 \\
Puerto Rico & Marilyn & 16 Sep 1995 & 1996 & 78 & 0.79 & 0.30 & 4.5 & 2.3 & 4.9 \\
Bangladesh & Sidr & 16 Nov 2007 & 2008 & 139 & 0.62 & 0.20 & 7.1 & 6.0 & 5.0 \\
Haiti & Matthew & 4 Oct 2016 & 2017 & 4 & 0.99 & 0.17 & 1.8 & 2.5 & 1.7 \\
Tonga & Waka & 30 Dec 2001 & 2002 & 183 & 0.50 & 0.16 & 1.5 & 4.4 & 0.1 \\
Bangladesh & unnamed & 30 Nov 1988 & 1989 & 153 & 0.58 & 0.16 & 2.4 & 2.8 & 5.6 \\
Palau & Haiyan & 7 Nov 2013 & 2014 & 38 & 0.90 & 0.07 & $-$1.4 & 4.2 & 8.6 \\
\bottomrule
\end{tabular}\space{}
\tablenotes{``Days since close'' counts days since the end of the GDP period labelled with the storm's calendar year. ``Share of year left'' refers to the period that contains the storm. WDI growth appears for the calendar-matched label, the reporting label and its successor. $^{a}$ The WDI series has a break. The UN series records a rise of 3.8 percent.}
\end{table}

\renewcommand{\arraystretch}{1}
\clearpage
\section{Regression fit and the choice of calendar}
\setlength{\intextsep}{7pt}
\label{app:fit}

In Table~\ref{tab:alignment} we add the differences between the two sets of exposure variables at lags $-1$, 0 and 1 to each model in turn. If a model captures the response fully, the added terms should have zero coefficients. They can also pick up other differences, including variation in the response across economies.

\begin{figure}[!htbp]
\centering
\includegraphics[width=0.90\textwidth]{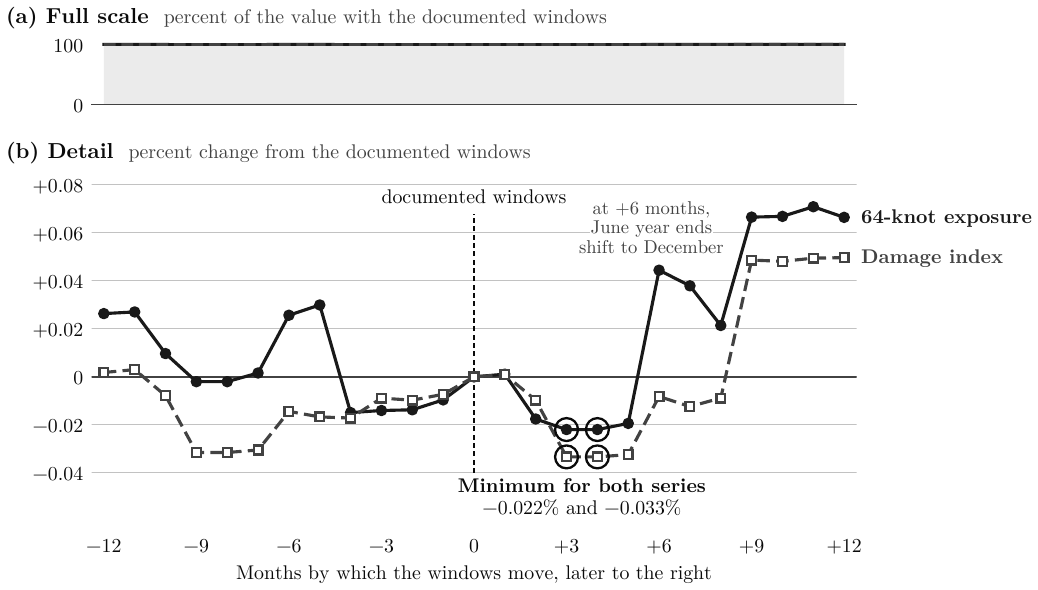}
\caption{Fit after shifting the reporting periods of fiscal reporters}
\label{fig:offset}
\fignotes{The zero on the horizontal axis marks the documented periods. Positive offsets move them to later months. Panel (a) expresses the residual sum of squares as a percentage of its value at zero. Panel (b) enlarges the changes around that value. The regression estimates separate coefficients for fiscal-year observations.}
\end{figure}

All three encompassing tests with clustered $p$-values at or below 0.01 reject the reporting model. Two exclude Puerto Rico. The clustered $p$-values fall as low as 0.006, while the rotation ranks range from 0.09 to 0.98 (Table~\ref{tab:alignment}). Figure~\ref{fig:offset} shows the fit when we shift all fiscal reporting periods by whole months.

Table~\ref{tab:loss} gives the results for the single-coefficient model. The regressor traces the effect on growth of a permanent one percent loss of output, split between the storm year and the next (Section~\ref{sec:aggregation}). The two matches give similar estimates when entered separately.

When both regressors enter together, the calendar coefficient is negative and the reporting-period coefficient positive. For 64-knot exposure the clustered $t$-ratios are $-2.5$ and 2.3. The rotation ranks are 0.14 and 0.16. The rotation ranks compare these estimates with those obtained after shifting entire storm histories (Section~\ref{sec:data}).

\begin{table}[htbp]
\centering
\caption{Encompassing tests for the two exposure periods}
\label{tab:alignment}
\footnotesize
\setlength{\tabcolsep}{4pt}
\begin{tabular}{llcccccc}
\toprule
& & \multicolumn{3}{c}{Added to the calendar model} & \multicolumn{3}{c}{Added to the reporting model} \\ \cmidrule(lr){3-5}\cmidrule(lr){6-8}
Sample & Index & $F$ & cluster $p$ & rotation $R$ & $F$ & cluster $p$ & rotation $R$ \\
\midrule
All economies & 64-knot exposure & 2.74 & 0.083 & 0.41 & 1.77 & 0.200 & 0.49 \\
 & Damage index & 3.18 & 0.057 & 0.51 & 6.36 & 0.006 & 0.26 \\
 & 34-knot exposure & 3.50 & 0.044 & 0.21 & 1.50 & 0.257 & 0.55 \\
\addlinespace
Without Puerto Rico & 64-knot exposure & 0.25 & 0.858 & 0.98 & 5.89 & 0.009 & 0.54 \\
 & Damage index & 0.70 & 0.570 & 0.96 & 2.59 & 0.098 & 0.82 \\
 & 34-knot exposure & 3.54 & 0.045 & 0.26 & 5.68 & 0.010 & 0.09 \\
\bottomrule
\end{tabular}\space{}
\tablenotes{The $F$ statistics test the three differences in exposure at lags $-1$, 0 and 1 jointly. For ``Cluster $p$'' the denominator degrees of freedom equal the number of fiscal reporters less one. ``Rotation $R$'' compares the statistic with its distribution over 999 rotations of the storm histories by basin.}
\end{table}

\clearpage
\begin{table}[htbp]
\centering
\caption{Estimates under the assumption of a permanent output loss}
\label{tab:loss}
\footnotesize
\setlength{\tabcolsep}{6pt}
\begin{tabular}{lccccc}
\toprule
& \multicolumn{3}{c}{One at a time} & \multicolumn{2}{c}{Both together} \\ \cmidrule(lr){2-4}\cmidrule(lr){5-6}
Index & Reporting & Calendar & Difference & Reporting & Calendar \\
\midrule
64-knot exposure & $-$0.14 & $-$0.22 & $-$0.08 & 1.64 & $-$1.82 \\
 & (0.55) & (0.55) &  & (0.71) & (0.72) \\
 & [0.87] & [0.80] & [0.45] & [0.16] & [0.14] \\
Damage index & $-$14.0 & $-$14.6 & $-$0.6 & 17.6 & $-$32.1 \\
 & (7.2) & (7.2) &  & (8.5) & (10.0) \\
 & [0.12] & [0.10] & [0.45] & [0.21] & [0.09] \\
34-knot exposure & $-$0.24 & $-$0.27 & $-$0.03 & 0.98 & $-$1.24 \\
 & (0.38) & (0.38) &  & (0.90) & (0.89) \\
 & [0.41] & [0.36] & [0.23] & [0.36] & [0.27] \\
\bottomrule
\end{tabular}\space{}
\tablenotes{Estimates are percentages of GDP at full population exposure or a damage index of one. Negative values represent losses. ``One at a time'' uses each regressor separately. ``Both together'' includes both in one regression. The sample and fixed effects follow Table~\ref{tab:main}. Parentheses give standard errors clustered by economy. Brackets give rotation ranks from 999 draws by basin.}
\end{table}

\clearpage
\section{Additional evidence from quarterly accounts}

\begin{figure}[!htbp]
\centering
\includegraphics[width=0.90\textwidth]{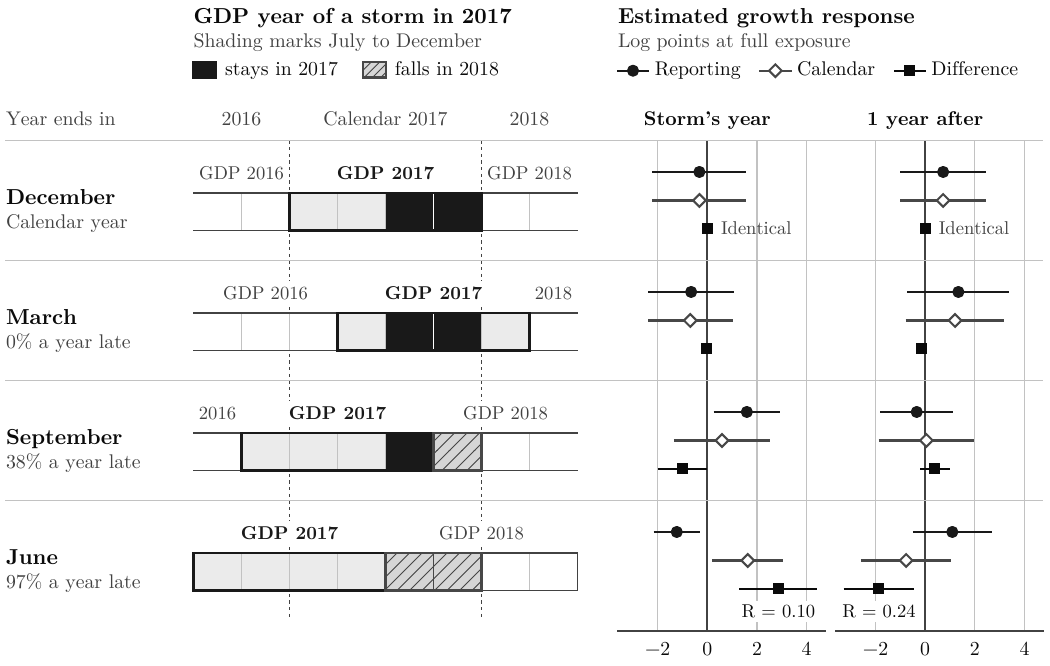}
\caption{Annual growth estimates for four ways of grouping the same quarters}
\label{fig:regroup}
\fignotes{The left panel illustrates the year assigned to each quarter. Percentages give the rounded weight at lag 1 on a response confined to the storm year. Estimates use the observations in Table~\ref{tab:quarterly}. Differences are calendar minus reporting. Lines show 95 percent intervals based on standard errors clustered by economy. $R$ compares the June estimates with rotations under no storm effect.}
\end{figure}

\begin{figure}[!htbp]
\centering
\includegraphics[width=0.86\textwidth]{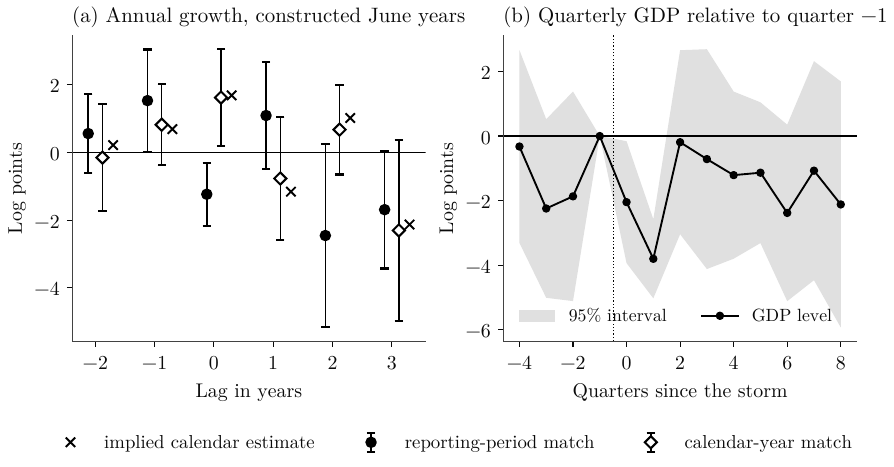}
\caption{Annual growth and quarterly GDP around the storm}
\label{fig:quarterly}
\fignotes{Panel (a) gives the full June estimates from Table~\ref{tab:quarterly}. Panel (b) uses 2,566 observations on 34 economies, 24 with exposure. We regress quarterly growth on 64-knot exposure with four leads, eight lags, economy-by-season and quarter effects. Both panels use 95 percent intervals clustered by economy.}
\end{figure}

\clearpage
\setstretch{1.00}
\section{Checks on the five weather indices}
\label{app:weather}

\emph{Selection.} In Palau, 30 of 52 observations meet the economy-wide criterion, but only one of the 22 with stable fiscal dates does. Eight meet the looser observation criterion. Restricting the first test to stable fiscal dates excludes Palau and Micronesia. With 514 adjustments, the largest shift in a current global coefficient is 0.16 of its calendar-year standard error. Outside Table~\ref{tab:windows}, WDI volumes and metadata give June year ends for Egypt and Uganda. We approximate Nepal's mid-July boundary with 14 July. See \texttt{windows.csv} for sources and \texttt{coverage\_weather.csv} for years.

Applying the WDI fiscal dates to every observation with a stable reporting period, regardless of the fit between the growth series, adds 156 observations in three economies (Australia, New Zealand and South Sudan). The 699 observations account for at most 7.6 percent of residual variation in each global index. The largest absolute change in a current coefficient relative to its original standard error is 0.26, for drought. This exercise treats the additional dates as hypothetical.

\emph{Reconstructing exposure.} We follow the study's code to standardize each population-weighted daily observation against the same day of the year in the preceding 30 years. We compare reconstructed calendar averages with archived values for the 196 economies in the regression. Our reconstructed calendar-year storm index differs from the archived series by less than $2\times10^{-8}$ in absolute value. Across all five indices the largest discrepancy is 0.0144, for heat. The reconstruction misses the first two days of some spells at the start of the series in January 1970. The earliest day we use to adjust an exposure period, including the lags, is 1 July 1978. For the 543 selected observations, all calendar averages agree to within $10^{-7}$. Using the reconstructed calendar averages for those observations changes the estimated differences in the 16 economies by less than $10^{-6}$.

\emph{Incomplete periods.} The 2023 GDP labels for India, Iran and Myanmar cover months in 2024. Dropping these three observations changes each same-year weight in the 16 economies by less than 0.3 percentage points. Restricting the comparison to the 540 observations for which we can change all three periods leaves the same-year heatwave weight at 63 percent.

\begin{table}[htbp]
\centering
\caption{Timing weights for a response in the current reporting year, in percent}
\label{tab:weatherlags}
\footnotesize
\setlength{\tabcolsep}{4pt}
\begin{tabular}{lccccccccc}
\toprule
& \multicolumn{3}{c}{All 10,161 observations} & \multicolumn{3}{c}{832 observations} & \multicolumn{3}{c}{543 selected rows} \\
\cmidrule(lr){2-4}\cmidrule(lr){5-7}\cmidrule(lr){8-10}
Index & Year 0 & Year 1 & Year 2 & Year 0 & Year 1 & Year 2 & Year 0 & Year 1 & Year 2 \\
\midrule
Storms & 97.0 & 2.8 & $-$0.1 & 72.8 & 24.9 & $-$3.5 & 55.1 & 44.0 & $-$5.1 \\
Floods & 100.0 & 0.0 & 0.0 & 80.0 & 2.9 & 0.4 & 4.4 & 12.2 & $-$1.7 \\
Droughts & 97.9 & 2.2 & $-$0.2 & 81.0 & 20.0 & $-$3.0 & 66.6 & 35.8 & $-$6.1 \\
Heatwaves & 98.4 & 1.7 & $-$0.2 & 73.9 & 26.2 & $-$2.5 & 62.6 & 37.3 & $-$4.7 \\
Cold spells & 97.6 & 2.2 & $-$0.1 & 77.9 & 19.9 & $-$1.8 & 60.4 & 37.1 & $-$1.4 \\
\bottomrule
\end{tabular}\space{}
\tablenotes{The middle group includes all years of the 16 economies. The last group includes only the observations selected for a change of dates. Each entry is a coefficient on the indicated lag of the calendar-year index when the outcome is the same index measured over the current GDP period, multiplied by 100. We include the other indices and their lags, lagged growth, and economy and year effects. The replication files give the coefficients on the other indices.}
\end{table}

\emph{Sample restrictions.} The last three columns of Table~\ref{tab:weatherlags} retain only the 543 observations selected for a change of dates. The next-year weight for heatwaves rises from 26 to 37 percent. For floods, the same-year weight falls to 4 percent. Only nine observations across five economies have positive calendar-year flood exposure in this sample. In Myanmar, for example, the flood index is positive in calendar year 1994. The exposure falls in the GDP year labelled 1993. A calendar match places the rain one year after any immediate response. The published regression includes no lead to capture that response.

\clearpage
\emph{Missing GDP growth.} Lines 49--52 of \texttt{NRVZ\_2026\_AppendixTableA1.do} cap growth at its first and 99th percentiles. In Stata the comparison used to impose the cap also holds for missing values, so 230 observations with missing GDP data enter the sample with growth at the 99th percentile. Excluding rows with missing current or lagged growth changes the storm coefficient from $-3.66$ to $-2.97$ and leaves the effect of changing the dates about the same (lower panel of Table~\ref{tab:published}). Among emerging and developing economies, the storm coefficient moves from $-5.46$ to $-4.98$ when we change the dates under the original rule. Keeping calendar dates and requiring observed growth gives $-4.85$.

\begin{table}[!htbp]
\centering
\caption{Storm coefficients in \protect\citet{nguyen2026} by exposure period}
\label{tab:published}
\footnotesize
\setlength{\tabcolsep}{5pt}
\begin{tabular}{lcrlrlrl}
\toprule
Sample & Lag & \multicolumn{2}{c}{Calendar match} & \multicolumn{2}{c}{Reporting match} & \multicolumn{2}{c}{Difference} \\
\midrule
\multicolumn{8}{l}{\textit{Published treatment of missing growth}} \\
All & 0 & $-$3.66 & (1.96) & $-$3.47 & (1.98) & $-$0.20 & (0.32) \\
\quad $n=10,161$ & 1 & 6.14 & (2.10) & 6.27 & (2.08) & $-$0.13 & (0.36) \\
 & 2 & $-$1.98 & (2.37) & $-$2.34 & (2.38) & 0.37 & (0.41) \\
\addlinespace[2pt]
Emerging and developing & 0 & $-$5.46 & (2.26) & $-$4.98 & (2.29) & $-$0.48 & (0.31) \\
\quad $n=8,133$ & 1 & 7.09 & (2.35) & 6.93 & (2.33) & 0.16 & (0.34) \\
 & 2 & $-$2.52 & (2.74) & $-$3.00 & (2.76) & 0.48 & (0.47) \\
\addlinespace[2pt]
Re-dated economies & 0 & $-$6.91 & (7.19) & $-$6.17 & (7.26) & $-$0.74 & (3.18) \\
\quad $n=832$ & 1 & 10.86 & (5.47) & 8.51 & (4.89) & 2.36 & (2.58) \\
 & 2 & $-$6.48 & (3.98) & $-$9.64 & (5.58) & 3.16 & (2.78) \\
\addlinespace
\multicolumn{8}{l}{\textit{Missing growth left missing}} \\
All & 0 & $-$2.97 & (1.93) & $-$2.79 & (1.94) & $-$0.18 & (0.31) \\
\quad $n=9,913$ & 1 & 5.46 & (2.07) & 5.61 & (2.05) & $-$0.15 & (0.35) \\
 & 2 & $-$2.49 & (2.37) & $-$2.84 & (2.39) & 0.35 & (0.41) \\
\addlinespace[2pt]
Emerging and developing & 0 & $-$4.85 & (2.22) & $-$4.39 & (2.24) & $-$0.46 & (0.30) \\
\quad $n=7,938$ & 1 & 6.92 & (2.35) & 6.78 & (2.34) & 0.14 & (0.32) \\
 & 2 & $-$2.33 & (2.79) & $-$2.80 & (2.82) & 0.48 & (0.46) \\
\addlinespace[2pt]
Re-dated economies & 0 & $-$6.91 & (7.19) & $-$6.17 & (7.26) & $-$0.74 & (3.18) \\
\quad $n=832$ & 1 & 10.86 & (5.47) & 8.51 & (4.89) & 2.36 & (2.58) \\
 & 2 & $-$6.48 & (3.98) & $-$9.64 & (5.58) & 3.16 & (2.78) \\
\bottomrule
\end{tabular}\space{}
\tablenotes{We follow the impact column of the study's Appendix Table A1, regressing growth on lagged growth and five weather indices at lags 0 to 2 with economy and year effects. The first two groups in the upper panel reproduce the published estimates under the calendar match. We adjust at least one exposure period for 543 observations. Parentheses give standard errors clustered by economy. ``Difference'' is calendar minus reporting. }
\end{table}

\begin{table}[!htbp]
\centering
\caption{Current-year coefficients with alternative sample restrictions}
\label{tab:weathercheck}
\footnotesize
\setlength{\tabcolsep}{4pt}
\begin{tabular}{lcccccccc}
\toprule
& \multicolumn{4}{c}{Observed growth only ($n=9{,}913$)} & \multicolumn{4}{c}{Selected observations ($n=543$)} \\
\cmidrule(lr){2-5}\cmidrule(lr){6-9}
Index & Cal. & Rep. & Diff. & (SE) & Cal. & Rep. & Diff. & (SE) \\
\midrule
Storms & $-$2.971 & $-$2.787 & $-$0.185 & (0.313) & 2.339 & 2.009 & 0.330 & (5.583) \\
Floods & $-$0.289 & $-$0.288 & $-$0.002 & (0.003) & 10.410 & 7.912 & 2.498 & (6.394) \\
Droughts & $-$2.010 & $-$1.921 & $-$0.090 & (0.386) & $-$5.269 & $-$6.055 & 0.786 & (5.836) \\
Heatwaves & $-$1.344 & $-$1.476 & 0.132 & (0.075) & 3.036 & 0.342 & 2.693 & (1.212) \\
Cold spells & 0.745 & 0.911 & $-$0.166 & (0.097) & 0.450 & 5.041 & $-$4.591 & (1.612) \\
\bottomrule
\end{tabular}\space{}
\tablenotes{The specification and units are those of Table~\ref{tab:weather}. Cal. and Rep. denote the calendar and reporting matches. Diff. gives calendar minus reporting, calculated before rounding. Parentheses give its paired standard error clustered by economy. }
\end{table}

\end{document}